\documentclass[acmsmall,nonacm,screen]{acmart}

\usepackage{booktabs}
\usepackage{xcolor}

\setcopyright{none}
\renewcommand\footnotetextcopyrightpermission[1]{}

\begin{document}

\title{Measuring Solution Convergence in AI-Assisted Programming: Author-Controlled Validation and Cross-Context Evidence}

\author{Daniel M. Muepu}
\affiliation{\institution{University of Aizu}\city{Aizu-Wakamatsu}\state{Fukushima}\country{Japan}}
\author{Yutaka Watanobe}
\affiliation{\institution{University of Aizu}\city{Aizu-Wakamatsu}\state{Fukushima}\country{Japan}}
\author{Md Faizul Ibne Amin}
\affiliation{\institution{University of Aizu}\city{Aizu-Wakamatsu}\state{Fukushima}\country{Japan}}
\author{Kenta Nanaumi}
\affiliation{\institution{University of Aizu}\city{Aizu-Wakamatsu}\state{Fukushima}\country{Japan}}
\author{Misaka Kuryu}
\affiliation{\institution{University of Aizu}\city{Aizu-Wakamatsu}\state{Fukushima}\country{Japan}}
\renewcommand{\shortauthors}{Muepu et al.}

\begin{abstract}
Do programmers who use AI assistants submit solutions that are more alike? Programmers reuse templates, so a similarity measure can respond to the author instead of the solution. On an author-controlled validation task, standard measures reach AUCs of 0.515 to 0.625, while a contrastively fine-tuned code embedding reaches 0.961 and barely responds to a shared unused template. On 589 problems of a public online judge, before and after ChatGPT, measures that respond to authors or templates report convergence, whereas the fine-tuned measure shows a median change near zero (challenge: +0.001, 95\% CI $[-0.004, +0.006]$). In a four-hour AI-permitted session with every AI request logged (21 participants, 217 first accepted solutions), accepted solutions are more alike than pre-AI solutions of the same origin (+0.113, 95\% CI $[+0.084, +0.141]$), and 82.1\% of first accepted submissions that followed an AI code answer are token-identical to it. Fresh model answers are already more alike than pre-AI solutions, and on problems that single requests solved, accepted submissions are not detectably more alike than correct model answers. Solutions are thus markedly more alike where AI use is pervasive and observed, and apparent convergence depends on the measure.
\end{abstract}



\maketitle

\section{Introduction}

Generative AI assistants have become part of everyday programming~\cite{daniotti2026science,denny2024era}. Most studies of their effect look at the individual programmer: how fast a task is completed, how correct the result is, and how the interaction unfolds~\cite{kazemitabaar2023novice,prather2023robots,muepu2025comparative}. Their effect on the collective, that is, on how much the work of many people differs from one another, has received less attention. In creative writing, AI assistance made individual stories better but the set of stories more alike~\cite{doshi2024generative}, and a homogenizing effect of language models has been described more broadly for human expression and thought~\cite{sourati2026homogenizing}. For code, model-generated solutions are algorithmically less diverse than human ones~\cite{lee2025diversely,jangra2026divalgo}. Whether \emph{programmers} who use AI produce more uniform solutions is less clear. In a lab study with 20 students, solutions to algorithmic tasks were more alike with an assistant than without one~\cite{saghi2026likepath}. A study of 50 long-lived repositories found no uniform homogenization, and Java code became less similar~\cite{marchezan2026homogenize}. In an introductory course, exact peer copies fell sharply between a pre-ChatGPT and a post-ChatGPT cohort, while similarity rose on another assignment~\cite{zuzartereis2026clash}.

Two gaps make these results hard to combine. The first is measurement. Competitive and student programmers reuse personal templates, such as input routines, macros, and utility functions, so two programs by the same author can look alike even when they solve different problems. A similarity measure that responds to such shared style registers ``convergence'' whenever the mix of authors changes. This study therefore validates every measure with an author-controlled protocol that contrasts different authors' solutions to the same problem with one author's solutions to different problems. The second gap is scope. Laboratory studies characterize assisted programming under controlled conditions, and repository and cohort studies characterize populations over time. This study combines both views: logged AI use in one session, and a same-problem comparison across eligible problems of a public online judge before and after AI assistants became available.

This study addresses both gaps. It treats measurement as a research question of its own and then applies a validated measure to two complementary settings: a four-hour AI-permitted session on the final-round problems of the PC Koshien 2026 programming contest~\cite{pck2026rules}, in which every AI request and answer was logged (PCK 2026), and contest and course problems of a public online judge~\cite{wasik2018survey}, Aizu Online Judge (AOJ)~\cite{watanobe2022online}, each compared with itself before and after the release of ChatGPT. The study is guided by the following research questions:
\begin{itemize}
\item \textbf{RQ1:} To what extent do code-similarity measures track the solution rather than the author, and can a measure be built that does?
\item \textbf{RQ2:} To what extent are accepted solutions from a logged AI-permitted session more alike than pre-AI accepted solutions to problems of the same origin?
\item \textbf{RQ3:} To what extent are accepted solutions to the same online-judge problems more alike after the release of ChatGPT than before, and how large a median change on eligible problems can be ruled out?
\item \textbf{RQ4:} At which points of the assisted programming process does the similarity arise, and does a shared provider or model explain it?
\end{itemize}

The study compares 15 similarity measures under one validation protocol, uses the measure with the highest validation AUC on held-out problems and authors as the primary measure in the field and platform analyses, and reports all other measures alongside. Its central result is that whether AI makes code more alike depends on two things that studies of the question rarely control: a measure that tracks the solution rather than the author, and data that observe AI use. With both, solutions are markedly more alike where AI use is pervasive and logged, and the median change among the public C/C++ solutions of the online judge is close to zero. Without the first, measures that respond to the author or to template code report convergence on the online judge where the primary measure shows a median change close to zero.

The contributions of this study are summarized as follows:
\begin{itemize}
\item An author-controlled validation protocol for solution similarity (same problem and other author vs.\ same author and other problem, on held-out problems and authors, with a second test pool independent of model development and cluster-bootstrap intervals) together with a within-problem algorithm-discrimination test, evidence that common measures respond strongly to the author, and a measure built from a contrastively fine-tuned embedding and template stripping (AUC 0.961, MAP@R 0.655) that, in a controlled calibration, rises with shared solutions and barely responds to a shared unused template. On the online judge, measures that respond to the author or keep unused template code report convergence where the primary measure does not, so the choice of measure changes the answer to the homogenization question.
\item Field evidence that accepted solutions from a logged AI-permitted session are more alike than pre-AI solutions to problems of the same origin, consistent across 15 measures, within languages, under the raw view, against length-matched judge problems and pre-cut judge problems of the same contest origin, and stronger than the similarity of the AI answers the participants had in hand.
\item A same-problem, platform-scale comparison of public C/C++ solutions before and after ChatGPT on 349 challenge and 240 course problems, with placebo cuts, population-shift adjustments, an after window of equal length, a specification curve, and intervals that resample problems and solvers jointly; a conditional sensitivity analysis translates the upper confidence limit of the median change into the share of solvers who could have converged as strongly as in the logged session (6.3\% to 25.0\% under its stated assumptions).
\item A decomposition of the session's similarity along the assisted programming process (first and last AI answers, incorrect and correct answers, rejected and accepted submissions), in which similarity is descriptively higher at later and correct points of the process and does not rise with the number of attempts; a comparison with fresh model output judged for correctness, which is consistent with selection of correct model answers as a contributor to the session's similarity; and evidence that same-provider and same-alias pairs show no detectable increase in similarity.
\end{itemize}

\begin{figure}[t]
\centering
\includegraphics[width=\linewidth]{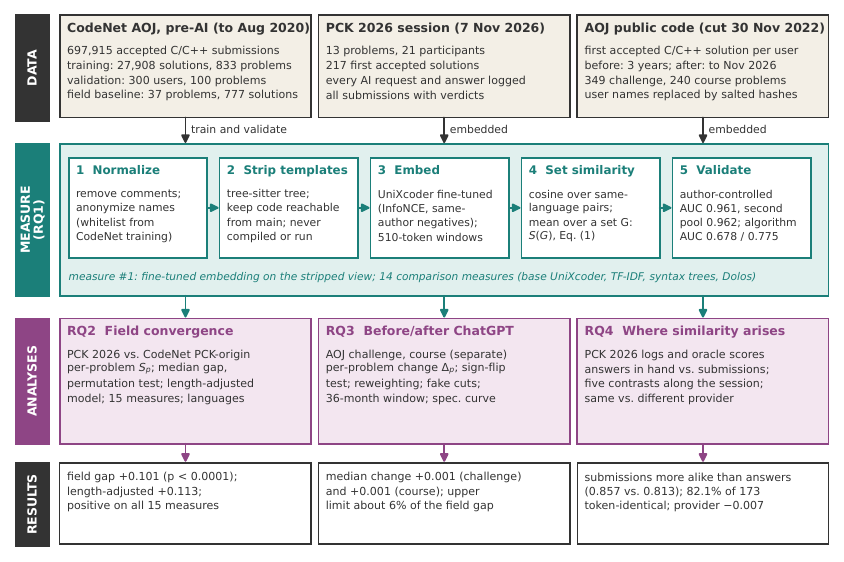}
\caption{Architecture of the study. Data: the three sources with their sizes. Measure (RQ1): the five steps from source code to a validated set similarity, trained and validated on pre-AI CodeNet data only; the other two sources are embedded with the resulting measure. Analyses: the comparisons and tests for RQ2--RQ4. Results: the main result of each analysis under measure \#1 (Sections~\ref{sec:rq2}--\ref{sec:rq4}).}\label{fig:architecture}
\end{figure}

The remainder of this paper is organized as follows. Section~\ref{sec:related} reviews related studies. Section~\ref{sec:measure} develops and validates the similarity measure (RQ1). Section~\ref{sec:data} describes the data. Sections~\ref{sec:rq2}--\ref{sec:rq4} present the results for RQ2--RQ4, followed by the discussion and limitations in Sections~\ref{sec:discussion} and~\ref{sec:limitations}. Section~\ref{sec:conclusion} concludes the paper, and Figure~\ref{fig:architecture} shows the architecture of the study.

\section{Related Work}\label{sec:related}

\subsection{Generative AI and the Diversity of What People Produce}
AI assistance can raise the quality of individual work while making the work of many people more alike. In a preregistered online experiment, writers who received story ideas from GPT-4 wrote stories that evaluators rated as more novel and useful, and the stories in the AI conditions were more similar to one another than those written without AI~\cite{doshi2024generative}. This study asks the same question for code, where the output must also pass a correctness check, and links it to logged AI use. Group-level homogenization has also been reported for ideas generated with ChatGPT, which were less semantically distinct across 36 users than ideas generated with an alternative creativity support tool~\cite{anderson2024homogenization}, and for argumentative essays co-written with InstructGPT, which were more similar across authors than essays written without model help, mainly through the text the model contributed~\cite{padmakumar2024diversity}. Recent work reports homogeneity in the creative output of language models themselves~\cite{wenger2026homogeneously}, benchmarks the linguistic diversity of model output~\cite{guo2025linguistic}, and reviews how language models homogenize human expression and thought~\cite{sourati2026homogenizing}.

\subsection{Diversity of Model-Generated Code}
Lee et al.~\cite{lee2025diversely} measured the algorithmic diversity of solutions to APPS problems with a language-model judge and clustering, and found that human solutions use more distinct algorithms than model solutions (an effective number of algorithms of 2.080 for humans vs.\ 1.216 for GPT-4o on introductory AtCoder problems). Jangra and Muresan~\cite{jangra2026divalgo} evaluated 24 code models on 7,623 problem instances and reported a Vendi score~\cite{friedman2022vendi} of 14.27 for human C++ solutions against 4.84 for the most diverse model; their fine-tuned embedding reached an AUC of 0.727 against judge labels of algorithm sameness. These studies concern model outputs rather than humans working with models, and their measures are validated against algorithm labels rather than author effects.

\subsection{Programmers Using AI: Similarity of Their Code}
The use of generative AI for programming has spread widely~\cite{daniotti2026science}, and computing education has examined its consequences for teaching and assessment~\cite{prather2023robots,denny2024era}. Studies of programmers working with AI have mostly examined individual outcomes, such as novices' performance and learning with code generators~\cite{kazemitabaar2023novice} and the problem-solving accuracy of different assistants~\cite{muepu2025comparative}, and systems that orchestrate several language models to scaffold programming help~\cite{muepu2026council}. A related line of work detects AI-generated code in courses~\cite{hoq2024detecting} and examines the limits of perplexity-based detectors~\cite{xu2026perplexity}; detection concerns the origin of individual programs, whereas this study measures how alike a set of solutions is.

Saghi et al.~\cite{saghi2026likepath} observed 20 students solving algorithmic and design tasks in Python with and without an LLM assistant; solutions to algorithmic tasks were 44.9\% closer to one another with the assistant (permutation $p=0.005$), and design tasks showed no significant difference. Marchezan et al.~\cite{marchezan2026homogenize} compared newly written functions in 50 long-lived repositories across snapshots from 2021, 2024, and 2026 with clone-detection models; similarity did not rise uniformly, and Java functions became less similar between the pre-LLM and LLM eras. Zuzarte Reis Claver et al.~\cite{zuzartereis2026clash} compared a 2022 and a 2024 cohort of an introductory course on the same three assignments with JPlag~\cite{prechelt2002jplag}; exact copies between students fell sharply on one assignment while similarity rose on another.

\subsection{Code Similarity Measurement}
Software plagiarism detectors compare token or syntax-tree fingerprints, as in MOSS~\cite{schleimer2003winnowing}, JPlag~\cite{prechelt2002jplag}, and Dolos~\cite{maertens2022dolos}. Code clone detection and code search use learned representations such as UniXcoder~\cite{guo2022unixcoder} and are benchmarked on POJ-104~\cite{mou2016tbcnn,lu2021codexglue}, where programs that solve the same problem count as clones. In these benchmarks, relevance is defined by the problem alone, so a pair of solutions by one person to different problems counts as a negative in the same way as any other pair; the author-controlled protocol of this study contrasts exactly these pairs with different people's solutions to the same problem. Code stylometry identifies the author of a program from layout, lexical, and syntactic features of the source~\cite{caliskan2015stylometry}, authorship signals survive even compilation to binaries~\cite{caliskan2018binaries}, and robust attribution has to withstand transformations of coding style~\cite{li2022ropgen}; for similarity measurement, this is the confound that the author-controlled protocol targets. Semantic clone benchmarks such as BigCloneBench~\cite{svajlenko2014bigclonebench} and scalable detectors such as SourcererCC~\cite{sajnani2016sourcerercc} define similarity by shared functionality, again without separating the author from the solution. Contrastive learning with hard negatives~\cite{oord2018cpc}, which has also been applied to code representations~\cite{jain2021contrastive}, and diversity indices such as the Vendi score~\cite{friedman2022vendi} provide the tools on which this study builds. Project CodeNet~\cite{puri2021codenet} supplies the pre-AI AOJ data. Submission data from online judges have also supported educational data mining~\cite{rahman2022edm}, the prediction of submissions and learning outcomes~\cite{mia2025predictive}, and the recommendation of programming problems from code~\cite{muepu2024ratings,muepu2025content}; these uses rely on code representations that reflect the solution, which is the property the author-controlled protocol tests.

\subsection{Research Gap and Position of This Study}
The lab study records AI use in a controlled setting, the repository and course studies follow populations over time, and the course study holds the problems fixed (Table~\ref{tab:position}). This study combines logged AI use in a session on contest problems, same-problem comparisons at platform scale before and after ChatGPT, and a measure validated against author effects on held-out problems and authors. Two earlier studies of the AI-permitted PC Koshien track evaluated LLM judges against contest verdicts~\cite{amin2026judge} and predicted submission success from multi-attempt trajectories~\cite{amin2026revision}, and a companion study of the 2026 session examines what code detectors and interaction records can establish about AI-code reuse~\cite{muepu2026beyond}. This study contributes the similarity of the session's accepted solutions and their relation to the AI answers the participants received.

\begin{table}[t]
\caption{Position of this study relative to the closest prior work.}\label{tab:position}
\footnotesize
\begin{tabular}{@{}llllll@{}}
\toprule
Study & Setting & Same & Before/after & AI use & Measure validated \\
& & problems & ChatGPT & logged & against author \\
\midrule
Saghi et al.~\cite{saghi2026likepath} & Lab, $N=20$ & yes & no (conditions) & yes & no \\
Marchezan et al.~\cite{marchezan2026homogenize} & 50 repositories & no & yes (eras) & no & no \\
Zuzarte Reis Claver et al.~\cite{zuzartereis2026clash} & Course, 2 cohorts & yes & yes & no & no \\
Lee et al.~\cite{lee2025diversely}; \cite{jangra2026divalgo} & Benchmarks & n/a & no & n/a & no \\
\textbf{This study} & Session, judge & \textbf{yes} & \textbf{yes} & \textbf{yes} & \textbf{yes} \\
\bottomrule
\end{tabular}
\end{table}

\section{Measuring Solution Similarity (RQ1)}\label{sec:measure}

\begin{figure}[t]
\centering
\includegraphics[width=\linewidth]{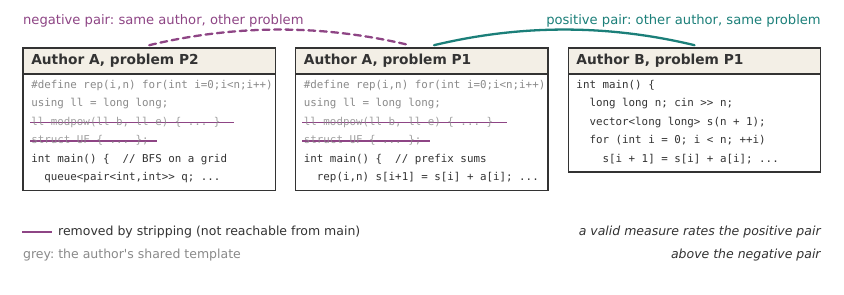}
\caption{Why the measure is validated against the author (invented code, for illustration only). Author~A reuses a personal template in solutions to two different problems, so a measure that responds to the template rates A's two programs as more alike than A's and B's solutions to the same problem. Template stripping removes the definitions that \texttt{main} never reaches, and the author-controlled validation requires the positive pair to score above the negative pair.}\label{fig:author}
\end{figure}

A convergence analysis needs a similarity measure that distinguishes the solution from the person who wrote it. Competitive programmers reuse personal templates across problems, so two programs by the same author can look alike even when they solve unrelated problems. This study therefore validates each measure before using it. Figure~\ref{fig:author} illustrates the problem with invented programs.

Three constructs of code similarity can be distinguished. \emph{Source-code similarity} compares programs as text, including identifiers, layout, and shared templates; clone and plagiarism detectors target it. \emph{Solution-level similarity} compares how programs solve a problem, independent of their author and of code that never runs; it is the construct of this study. \emph{Algorithmic similarity} asks whether two solutions use the same algorithm, a finer distinction within one problem. The validation below targets the solution-level construct: a measure that fails it can still serve source-code similarity, and the algorithm test of Section~\ref{sec:algo} examines the finer distinction.

\subsection{Views of the Code}
Every solution is analyzed in up to four views: \emph{raw}; \emph{comments removed}; \emph{anonymized}, in which identifiers outside a whitelist are replaced by placeholders, with the whitelist (keywords, standard-library names, and common identifiers) built from pre-AI CodeNet training items only; and \emph{template-stripped}, a static reachability-based representation of the anonymized code. In the stripped view, functions, macros, and type definitions that the syntax tree of \texttt{main} never references, directly or indirectly, are removed, and operator overloads are always kept; the view serves similarity measurement and is not intended to be executable. The stripping tool parses the code with tree-sitter and never compiles or runs it. The median share of code kept is 1.00 in every set; the mean share kept is 0.999 for the 217 PCK 2026 solutions, 0.935 for the 777 CodeNet solutions to PCK-origin problems, 0.883 in the validation pool (5,916 files), and 0.929 in the placebo pool (18,900 files). \texttt{main} was found in all but 28 of these 25,810 files.

\subsection{Measures}
Fifteen measures are compared (Table~\ref{tab:validation}): UniXcoder~\cite{guo2022unixcoder} embeddings, off-the-shelf (base) and fine-tuned, each on the anonymized and the template-stripped view, each uncentered and own-centered (centered on the mean of the set being compared), giving measures \#1--\#8; token TF-IDF (1--3-grams, truncated to 256 dimensions) on the anonymized view (\#9, \#10) and on the stripped view (\#14, \#15), uncentered and own-centered; syntax-tree TF-IDF over node-type sequences (\#11); Jaccard similarity of depth-2 and depth-3 subtree shapes (\#12); and Dolos~\cite{maertens2022dolos} (\#13). Measure \#1, the fine-tuned embedding on the stripped view without centering, is the primary measure of the field and platform analyses. For a set $G$ of solutions with representations $\mathbf{e}_i$ and languages $\ell_i$, the set similarity is the mean pairwise cosine similarity over pairs in the same language:
\begin{equation}\label{eq:setsim}
S(G) = \frac{1}{|\Pi(G)|}\sum_{(i,j)\in\Pi(G)} \frac{\mathbf{e}_i^{\top}\mathbf{e}_j}{\lVert\mathbf{e}_i\rVert\,\lVert\mathbf{e}_j\rVert},\qquad \Pi(G)=\{(i,j): i<j,\ \ell_i=\ell_j\}.
\end{equation}
Pairs of all languages are pooled, so each language contributes in proportion to its number of same-language pairs, and a set without any same-language pair is not analyzed; language-restricted analyses are reported in Section~\ref{sec:rq2}.
For Jaccard and Dolos, the cosine in~\eqref{eq:setsim} is replaced by the respective pairwise score. Own-centering removes the mean direction of each compared cell $C$ before~\eqref{eq:setsim} is applied, and the centered vectors are renormalized:
\begin{equation}\label{eq:centre}
\tilde{\mathbf{e}}_i = \mathbf{e}_i - \frac{1}{|C|}\sum_{k\in C}\mathbf{e}_k,\qquad i\in C.
\end{equation}
A cell pools all problems of one source and language (in the field study, e.g., all PCK 2026 C++ solutions; in the AOJ study, all solutions in one language on one side of the cut; in the validation, the whole pool), and it never consists of a single problem. Centering therefore removes a direction shared across the problems of a cell, such as a common coding style, while an approach shared by the solutions of one problem remains in the within-problem similarity. The own-centered measures serve as sensitivity variants of the uncentered ones.

\subsection{Fine-Tuning a Solution-Level Embedding}
The fine-tuned measure starts from UniXcoder and is trained contrastively with the InfoNCE loss~\cite{oord2018cpc} (temperature 0.05). Each training batch draws 16 problems; for problem $k$, an anchor $a_k$ and a positive $b_k$ are two different users' accepted solutions, and a hard negative $h_k$ is the anchor user's own solution to a problem outside the batch (or, if that user solved no other problem, another user's solution to a problem outside the batch). With $f(\cdot)$ the normalized embedding and $\tau$ the temperature, the loss is
\begin{equation}\label{eq:infonce}
\mathcal{L} = -\frac{1}{K}\sum_{k=1}^{K}\log\frac{\exp\big(f(a_k)^{\top}f(b_k)/\tau\big)}{\sum_{c\in\{b_1,\dots,b_K,h_1,\dots,h_K\}}\exp\big(f(a_k)^{\top}f(c)/\tau\big)},
\end{equation}
so the loss raises the similarity of different authors' solutions to the same problem and, through the hard negatives, lowers the similarity of one author's solutions to different problems. Each training item is shown in the anonymized or the stripped view with equal probability. Training uses 27,908 pre-AI CodeNet AOJ C++ solutions to 833 problems by 4,623 users (1,500 steps, 16 problems per batch, maximum length 384 tokens, learning rate $2\times10^{-5}$), with fixed settings, seed 2026, and no checkpoint selection. At inference, a program is embedded in windows of 510 tokens whose mean embeddings are averaged with weights proportional to window length, so no evaluated program is truncated. The training problems are disjoint from every evaluation set (the field comparison, validation, placebo, and AOJ before/after problems), the 300 validation users are excluded from training, and the model was frozen before any AOJ before/after data were analyzed. Because the training loss and the validation task share the same contrast, the validation AUC measures how far that contrast generalizes to problems and users not seen in training; the second test pool repeats this check on data used for no decision, and the within-problem algorithm test (Section~\ref{sec:algo}) and the controlled calibration (Section~\ref{sec:calib}) evaluate the measure on criteria that training did not optimize.

\subsection{Validation Protocol and Results}
On held-out problems and users (300 users and 100 problems; 188,212 same-problem/other-user pairs and 71,368 same-user/other-problem pairs), a measure that tracks the solution should rate two different users' solutions to the same problem as more similar than one user's solutions to two different problems. With $\mathcal{P}^{+}$ the same-problem/other-user pairs, $\mathcal{P}^{-}$ the same-user/other-problem pairs, and $s(\cdot)$ the pairwise similarity, the validation AUC is
\begin{equation}\label{eq:auc}
\mathrm{AUC} = \Pr\big(s(x^{+}) > s(x^{-})\big) + \tfrac{1}{2}\Pr\big(s(x^{+}) = s(x^{-})\big),\qquad x^{+}\in\mathcal{P}^{+},\ x^{-}\in\mathcal{P}^{-},
\end{equation}
where 0.5 means no separation and a value below 0.5 means that same-author pairs on different problems are rated as more similar than other-author pairs on the same problem. Same-problem retrieval is scored with MAP@R, which therefore measures retrieval of solutions to the same problem, not of solutions that use the same algorithm: for query $i$ with $R_i$ other solutions to its problem,
\begin{equation}\label{eq:mapr}
\mathrm{MAP@R} = \frac{1}{N}\sum_{i=1}^{N}\frac{1}{R_i}\sum_{r=1}^{R_i}\mathrm{rel}_i(r)\,\frac{1}{r}\sum_{q=1}^{r}\mathrm{rel}_i(q),
\end{equation}
where $\mathrm{rel}_i(r)=1$ if the $r$-th nearest solution solves the same problem. A measure is called \emph{validated} for the solution-level construct if its AUC is at least 0.7, the operational criterion of this study, taken from a common threshold for acceptable discrimination; the threshold was fixed in the AOJ analysis plan before any AOJ code was analyzed, after the validation results of the embedding measures were known. Section~\ref{sec:discussion} also relates the AOJ results to the AUC as a continuous value, without the threshold.

\begin{table}[t]
\caption{Validation of the similarity measures on held-out problems and users. Bold: validated (AUC $\geq$ 0.7). The two rows below the line are reference models outside the 15 measures.}\label{tab:validation}
\small
\begin{tabular}{@{}rllllr@{}}
\toprule
\# & Measure & View & Centering & AUC & MAP@R \\
\midrule
1 & UniXcoder fine-tuned & stripped & none & \textbf{0.961} & \textbf{0.655} \\
2 & UniXcoder fine-tuned & stripped & own & \textbf{0.961} & \textbf{0.656} \\
3 & UniXcoder fine-tuned & anonymized & none & \textbf{0.934} & \textbf{0.593} \\
4 & UniXcoder fine-tuned & anonymized & own & \textbf{0.932} & \textbf{0.598} \\
5 & UniXcoder base & stripped & none & 0.606 & 0.130 \\
6 & UniXcoder base & stripped & own & 0.605 & 0.135 \\
7 & UniXcoder base & anonymized & none & 0.545 & 0.102 \\
8 & UniXcoder base & anonymized & own & 0.522 & 0.106 \\
9 & Token TF-IDF & anonymized & none & 0.601 & 0.233 \\
10 & Token TF-IDF & anonymized & own & 0.610 & 0.236 \\
11 & Syntax-tree TF-IDF & anonymized & none & 0.552 & 0.125 \\
12 & Subtree shapes (Jaccard) & anonymized & none & 0.625 & 0.170 \\
13 & Dolos & anonymized & none & 0.515 & 0.117 \\
14 & Token TF-IDF & stripped & none & \textbf{0.703} & 0.298 \\
15 & Token TF-IDF & stripped & own & \textbf{0.710} & 0.300 \\
\midrule
-- & UniXcoder base & raw & none / own & 0.516 / 0.480 & 0.091 / 0.104 \\
-- & Qwen2.5-Coder, last layer~\cite{hui2024qwen25coder} & anonymized & none / own & 0.421 / 0.380 & 0.063 / 0.065 \\
\bottomrule
\end{tabular}
\end{table}

Standard measures reach AUCs of 0.515 to 0.625 on this author-controlled task. Dolos (0.515), the syntax-tree measures (0.552 and 0.625), token TF-IDF on anonymized code (0.60--0.61), and the off-the-shelf UniXcoder (0.52--0.61) are close to chance. The Qwen2.5-Coder hidden state lies below chance (0.38--0.42): to it, two solutions by the same author to different problems look more alike than two authors' solutions to the same problem. Template stripping improves every measure to which it is applied, raising token TF-IDF from 0.60 to 0.70 and the fine-tuned embedding from 0.934 to 0.961. Fine-tuning is the larger step: on the stripped view, the base model's AUC of 0.606 becomes 0.961, and MAP@R rises from 0.130 to 0.655. Own-centering changes the AUC of the fine-tuned measures by at most 0.002. A two-way cluster bootstrap over users and problems (1,000 resamples; each pair weighted by the multiplicities of its users and problems) gives 95\% intervals of $[0.935, 0.976]$ for the AUC of measure \#1 and $[0.606, 0.693]$ for its MAP@R, against $[0.563, 0.648]$ for the base model on the same view (\#5); the fine-tuning gain is +0.355 ($[+0.312, +0.395]$) in AUC and the stripping gain +0.027 ($[+0.013, +0.048]$). In absolute terms, the fine-tuned model on the stripped view gives a mean similarity of 0.752 for same-problem/other-user pairs and 0.388 for same-user/other-problem pairs; for the base model, the two values are 0.739 and 0.690.

The validation pool also informed the decision to add template stripping and fine-tuning, so a second test pool was built after the analyses, independent of model development: none of its problems or users entered training, model selection, or the first validation. It contains the CodeNet evaluation problems (placebo and AOJ before/after problems, never in training; their pre-AI solutions were used for the placebo cuts) outside the validation pool and the field comparison, and the users who are neither training nor validation users and solved at least three of these problems: 782 first accepted C++ solutions by 203 users (1,682 same-problem/other-user and 1,294 same-user/other-problem pairs). On this pool, measure \#1 reaches an AUC of 0.962 (95\% CI $[0.895, 0.991]$) and a MAP@R of 0.711 ($[0.656, 0.765]$); the base model on the same view reaches 0.603 ($[0.494, 0.699]$), and the fine-tuned model on the anonymized view 0.949. Across the reported run and three further training runs with seeds 1 to 3, the validation AUC of measure \#1 lies between 0.960 and 0.962, the second-pool AUC between 0.957 and 0.962, and the field gap of Section~\ref{sec:rq2} between +0.098 and +0.102 (length-adjusted +0.113 to +0.126). Training items longer than 384 tokens were cut (54\% of the stripped training items), a training-time limit; inference covers every program in full through the windows. At inference, 52\% of the PCK 2026 solutions, 20\% of the CodeNet field solutions, and 16\% of the validation solutions span more than one 510-token window.

\subsection{Algorithm Discrimination Within a Problem}\label{sec:algo}
The protocol above contrasts author and problem relationships, so a measure could pass it by recognizing the problem alone. A second test holds the problem fixed: within one problem, two solutions that use the same algorithm should be more similar than two that use different algorithms. With $\mathcal{P}^{=}_p$ and $\mathcal{P}^{\neq}_p$ the same-algorithm and different-algorithm pairs of problem $p$, the within-problem AUC is~\eqref{eq:auc} with $\mathcal{P}^{+}=\mathcal{P}^{=}_p$ and $\mathcal{P}^{-}=\mathcal{P}^{\neq}_p$, averaged over the problems that have both kinds of pairs:
\begin{equation}\label{eq:algauc}
\overline{\mathrm{AUC}}_{\mathrm{alg}} = \frac{1}{|\mathcal{Q}|}\sum_{p\in\mathcal{Q}} \mathrm{AUC}\big(\mathcal{P}^{=}_p, \mathcal{P}^{\neq}_p\big).
\end{equation}
Two pairs count as the same algorithm if their paradigm and technique labels are identical, and as different if they share no paradigm and no technique; pairs with partial overlap are left out. Two labelled sources are used. The first is the DivAlgo human pools~\cite{jangra2026divalgo}: 19,939 accepted C++ solutions to 920 test problems with paradigm, technique, and data-structure labels from the DivAlgo labeller, of which 524 problems have both kinds of pairs. The second is a sample of the held-out validation problems: 10 users' solutions to each of 30 problems (300 programs), labelled with the DivAlgo vocabulary under a written codebook by two LLM coders (Claude Opus 5.5, Anthropic, model identifier \texttt{claude-opus-5-5}, run on 30 November 2026 as two independent coders with different procedures: one program at a time; all programs of a problem first), with the same model as adjudicator for the 52 programs on which they disagreed. The two coders gave identical labels to 82.7\% of programs, and their same/partial/different classes for the 1,350 within-problem pairs agree with $\kappa=0.886$; 8 of the 30 problems have both kinds of pairs. In a blind check, a human coder labelled 60 programs from the code without seeing the LLM labels and agreed with the adjudicated label for 58 of them (97\%). A coder of a different model (Claude Sonnet 5.5, \texttt{claude-sonnet-5-5}), blind to all other labels, relabelled the 52 adjudicated programs from the code and the codebook: its label is identical to the adjudicated label for 17 of them and to one of the two coders' labels for 30, its paradigm sets match the adjudicated ones for 40, and the same/partial/different classes of the 404 within-problem pairs that involve these programs agree with $\kappa=0.63$. With its labels in place of the adjudicated ones, the strict within-problem AUC of measure \#1 on the AOJ sample is 0.820 on 10 problems, against 0.775 on 8. The codebook and the coding procedure are given in Supplementary Section~S6.

\begin{table}[t]
\caption{Within-problem algorithm discrimination~\eqref{eq:algauc}: mean per-problem AUC with 95\% problem-bootstrap intervals. Strict: identical vs.\ disjoint paradigm and technique labels; broader: identical vs.\ any non-identical labels. Paired differences use the same problems and resamples.}\label{tab:algo}
\footnotesize
\setlength{\tabcolsep}{3pt}
\resizebox{\linewidth}{!}{%
\begin{tabular}{@{}rlllll@{}}
\toprule
& & \multicolumn{2}{c}{DivAlgo} & \multicolumn{2}{c}{AOJ sample, LLM-coded} \\
\cmidrule(lr){3-4}\cmidrule(lr){5-6}
\# & Measure & Strict (524) & Broader (859) & Strict (8) & Broader (23) \\
\midrule
1 & Fine-tuned, stripped & 0.678 $[0.663, 0.691]$ & 0.610 $[0.602, 0.619]$ & 0.775 $[0.677, 0.868]$ & 0.661 $[0.594, 0.731]$ \\
3 & Fine-tuned, anonymized & 0.666 $[0.652, 0.680]$ & 0.601 $[0.592, 0.609]$ & 0.751 $[0.661, 0.843]$ & 0.647 $[0.580, 0.719]$ \\
14 & Token TF-IDF, stripped & 0.657 $[0.643, 0.670]$ & 0.602 $[0.594, 0.610]$ & 0.698 $[0.624, 0.798]$ & 0.638 $[0.570, 0.711]$ \\
5 & Base, stripped & 0.605 $[0.592, 0.619]$ & 0.567 $[0.559, 0.574]$ & 0.606 $[0.524, 0.699]$ & 0.585 $[0.529, 0.646]$ \\
7 & Base, anonymized & 0.591 $[0.578, 0.604]$ & 0.556 $[0.549, 0.563]$ & 0.572 $[0.489, 0.671]$ & 0.566 $[0.513, 0.625]$ \\
\midrule
\multicolumn{2}{@{}l}{\#1 $-$ \#14 (paired)} & +0.021 $[+0.008, +0.034]$ & +0.008 $[+0.001, +0.015]$ & +0.077 $[-0.017, +0.172]$ & +0.023 $[-0.030, +0.080]$ \\
\multicolumn{2}{@{}l}{\#1 $-$ \#5 (paired)} & +0.072 $[+0.058, +0.087]$ & +0.044 $[+0.035, +0.052]$ & +0.169 $[+0.076, +0.232]$ & +0.076 $[+0.009, +0.141]$ \\
\bottomrule
\end{tabular}}
\end{table}

\begin{figure}[t]
\centering
\includegraphics[width=\linewidth]{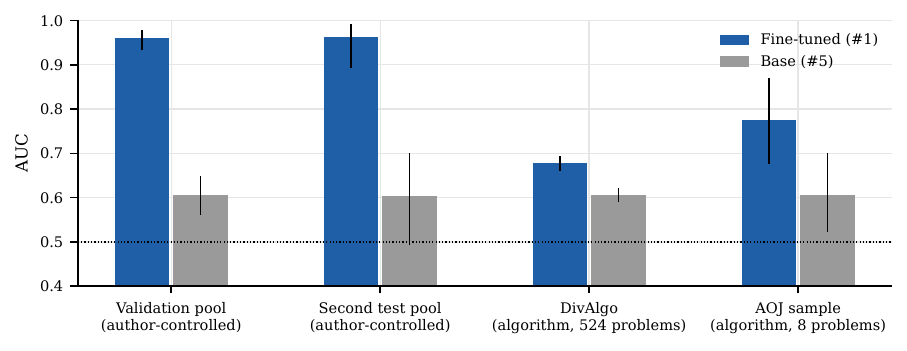}
\caption{AUC of the fine-tuned (\#1) and base (\#5) measures on the stripped view for four tasks: author-controlled discrimination on the validation pool and on the second test pool (two-way cluster-bootstrap intervals), and strict within-problem algorithm discrimination on DivAlgo and on the AOJ sample (problem-bootstrap intervals). The dotted line marks chance.}\label{fig:tasks}
\end{figure}

The fine-tuned measure separates algorithms within a problem better than the base model on both sources (Table~\ref{tab:algo}): 0.678 against 0.605 on DivAlgo and 0.775 against 0.606 on the AOJ sample. With measure \#1, same-algorithm pairs have a mean similarity of 0.756 and different-algorithm pairs 0.699 on DivAlgo (0.780 and 0.653 on the AOJ sample). The DivAlgo difference of 0.058 gives a scale for the later results: it is the average change in similarity when a pair of solutions that use different algorithms is replaced by a pair that uses the same one. Clusters of solutions formed with measure \#1 do not reproduce the number of labelled algorithms per problem: with average linkage cut at the similarity that best separates the two kinds of pairs (0.745), the estimated and labelled counts in random sets of seven solutions have a Spearman correlation of $-0.23$ on 916 DivAlgo problems and +0.20 on the 30 problems of the AOJ sample. The analyses therefore use the similarity scale and report no cluster counts as results (Supplementary Section~S9). In the broader comparison, which treats every pair with non-identical labels as different and keeps 859 DivAlgo and 23 AOJ problems, the AUC is 0.610 and 0.661: clearly different approaches are separated better than closely related variants. The paired advantage over token TF-IDF on the stripped view is small on DivAlgo (+0.021 strict, +0.008 broader) and larger on the AOJ sample (+0.077 strict, with an interval that includes zero), whereas the advantage over the base model is clear on both (Table~\ref{tab:algo}). Within-problem similarity under the primary measure therefore carries information about the algorithm, at a lower level of separation than between problems, and the main gain of fine-tuning lies in separating the problem from the author (Figure~\ref{fig:tasks}).

\subsection{Controlled Calibration}\label{sec:calib}
The validation uses natural pairs and cannot show how a measure responds to a known amount of convergence. A controlled calibration therefore builds groups of known content. For each of the 100 validation-pool problems, the solutions of 21 distinct users form a group, and the solution of a further user serves as a shared answer. In $k$ of the 21 slots ($k=10$ or 21), the program is replaced in one of three ways: by a copy of the shared answer with identifiers renamed at random and the layout changed (\emph{shared solution}); by such a copy placed below the slot owner's own code before \texttt{main} (\emph{shared solution in personal templates}); or by the slot owner's own program with one common contest template on top, made of macros, type definitions, and helper functions that \texttt{main} never calls (\emph{shared template}). A measure of the solution-level construct should rise in the first two cases and barely respond in the third. Table~\ref{tab:calib} gives the median over problems of $S(k)-S(0)$ in~\eqref{eq:setsim}.

\begin{table}[t]
\caption{Controlled calibration on the 100 validation-pool problems: median change in group similarity when $k$ of 21 programs share a solution, share a solution inside personal templates, or share an unused contest template. Ratio: template response over shared-solution response at $k=21$.}\label{tab:calib}
\footnotesize
\setlength{\tabcolsep}{3.5pt}
\begin{tabular}{@{}rllrrrrrr@{}}
\toprule
& & & & \multicolumn{2}{c}{Shared solution} & In templates & Shared template & \\
\cmidrule(lr){5-6}\cmidrule(lr){7-7}\cmidrule(lr){8-8}
\# & Measure & View & $S(0)$ & $k=10$ & $k=21$ & $k=21$ & $k=21$ & Ratio \\
\midrule
1 & Fine-tuned & stripped & 0.756 & +0.026 & +0.244 & +0.172 & +0.008 & 0.03 \\
3 & Fine-tuned & anonymized & 0.741 & +0.029 & +0.259 & +0.155 & +0.049 & 0.19 \\
5 & Base & stripped & 0.749 & +0.039 & +0.249 & +0.163 & +0.094 & 0.38 \\
7 & Base & anonymized & 0.741 & +0.043 & +0.256 & +0.138 & +0.188 & 0.74 \\
14 & Token TF-IDF & stripped & 0.449 & $-0.036$ & +0.550 & +0.255 & +0.042 & 0.08 \\
9 & Token TF-IDF & anonymized & 0.424 & $-0.016$ & +0.576 & +0.162 & +0.291 & 0.50 \\
\bottomrule
\end{tabular}
\end{table}

Measure \#1 rises by +0.244 when all 21 programs share the solution and by +0.172 when the shared solution sits in personal templates, and it rises by +0.008 under the shared template, 3\% of its response to the shared solution. The other measures respond to the template with 8\% to 74\% of their response to the shared solution: the fine-tuned model on the anonymized view with +0.049, the base model with +0.094 (stripped) and +0.188 (anonymized), and token TF-IDF with +0.042 (stripped) and +0.291 (anonymized). Stripping removes most of the template response, and fine-tuning most of the remainder. For measure \#1, stripping removes a template that \texttt{main} never calls by design, so its small response shows that the stripping step works as intended; the informative result is the contrast between measures, which separates those that respond to unused template code from those that do not. Token TF-IDF responds strongly once all programs share a solution but not when half of them do ($-0.036$ and $-0.016$ at $k=10$), whereas the embeddings rise at both levels.

\subsection{Stability Before AI Assistance}
Historical placebo cuts assess the temporal stability of each measure. Fake cuts were applied on 1 January 2014, 2016, and 2018 to pre-AI CodeNet AOJ data, with three-year windows on each side, each user's first accepted C/C++ solution, and the same sampling rules as the AOJ study. The per-problem difference is computed as in~\eqref{eq:delta}, with the later window in place of the after side. On 150 other problems per cut, the median late-minus-early difference for the primary measure (\#1) is $-0.001$, $+0.001$, and $0.000$, and every 95\% bootstrap interval contains zero. On the same challenge problems as the AOJ study (320 of the 376 problems are in CodeNet; 134--136 meet the sample-size rule at each cut), the median differences are $-0.012$ (95\% CI $[-0.017, -0.007]$; sign-flip $p=0.001$), $-0.003$ ($p=0.44$), and $-0.001$ ($p=0.62$) (Figure~\ref{fig:timeline}). Before AI assistance, similarity on these problems was flat or fell slightly. The 95th percentile of the absolute per-problem difference is 0.066--0.081. The other embedding measures drift by at most $\pm$0.03 at every cut, and the syntax-tree and Dolos measures by $-0.014$ to $+0.000$.

\section{Data}\label{sec:data}

\begin{figure}[t]
\centering
\includegraphics[width=\linewidth]{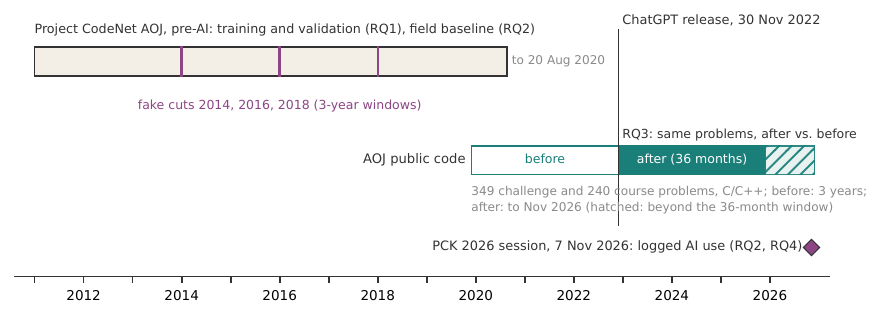}
\caption{Data sources on a time axis. Pre-AI CodeNet AOJ data (to 20 August 2020) provide the training and validation data, the field baseline, and the fake cuts of 2014, 2016, and 2018; public AOJ code is compared on the same problems in three years before and up to four years after the release of ChatGPT, with an after window of 36 months as a robustness check; the PCK 2026 session took place on 7 November 2026.}\label{fig:datatimeline}
\end{figure}

Figure~\ref{fig:datatimeline} places the data sources on a common time axis.

\subsection{PCK 2026 Field Data}
The PCK 2026 session took place at the University of Aizu on 7 November 2026, from 13:45 to 17:45 JST, with the 13 final-round problems of the PC Koshien 2026 programming contest~\cite{pck2026rules}. The session was part of a workshop at the University of Aizu, through which the participants were recruited; the AI-permitted group worked in its own room, apart from the official contest, and was not competing. Participants could ask AI assistants through an instrumented environment from their first request, with stronger model aliases unlocking after more requests on the same problem, and every request and answer was logged. The analysis uses the 21 participants with at least one accepted solution, 13 problems, and 217 first accepted solutions (each participant's first accepted submission to each problem; 129 C++, 26 C, and 62 Java). The AI ledger records the provider (OpenAI, Anthropic, or Google) and the model alias of every answer. For the source analysis, each solver is labeled with the provider and alias that supplied most of their answers to the problem.

\subsection{CodeNet AOJ (Pre-AI)}
Project CodeNet~\cite{puri2021codenet} contains accepted AOJ submissions up to 20 August 2020, before any public code assistant built on a large language model. All 697,915 accepted C/C++ submissions to 2,505 problems were extracted; they serve as training and validation data (disjoint problem sets) and as the placebo data. The field baseline consists of the first accepted C, C++, and Java solutions to the 37 PCK-origin problems in CodeNet with at least 21 such solutions, of which 21 per problem were drawn at random with a fixed seed (777 solutions: 667 C++, 63 C, and 47 Java). Matching CodeNet submissions to the AOJ accepted-solution listings by problem and submission time ($\pm$1\,s, unique match) shows that 97.0\% of the 38,206 matched submissions are public (37,046 public, 813 private, and 347 without a setting).

\subsection{AOJ Public Code Before and After ChatGPT}
AOJ is an online judge for programming education and contests that judges submitted programs against test data~\cite{watanobe2022online}. Its problems divide into challenge problems, which come from contests such as PC Koshien, JOI, and ICPC, and course problems, which come from AOJ's teaching courses. This study treats them as two separate studies and never pools them; the main study uses the challenge problems, which resemble the PCK 2026 problems. A problem is usable if at least 21 distinct users (the size of the PCK 2026 cohort) submitted a public accepted C/C++ solution on each side of the cut at 30 November 2022 (UTC), with the three years before the cut as the before window (30 November 2019 to 29 November 2022) and the period from 30 November 2022 to data collection in November 2026 as the after window. On this basis, 376 challenge problems are usable (124 from PCK, 53 from JOI, 189 from ICPC including JAG, and 10 others), 130 of them with at least 50 solvers per side, and 245 course problems are usable. Each user's first accepted public C/C++ solution was collected, up to 25 per side and problem (challenge: 9,267 before and 9,225 after; course: 6,125 and 6,121); for the analysis, $n=\min(n_B, n_A, 25)$ eligible solutions per side are drawn at random with a fixed seed, so both sides of a problem have the same $n$.

\subsection{Solver Population Before and After the Cut}
Among first accepted solutions to challenge problems (all policies, metadata only), C/C++ fell from 77.0\% to 61.5\% and Python rose from 8.3\% to 29.3\% after the cut; the median number of other problems the solver had already solved fell from 66 to 45; and 18.0\% of solvers after the cut had been active before it. Course problems show the same language shift (Python 24.2\% to 45.5\%) with unchanged experience (median 16 to 15). The AOJ study therefore restricts to C/C++ and adjusts for experience and returning solvers. Supplementary Section~S7 describes the population and the contest of origin of the problems in full.

\subsection{Ethics and Data Handling}
The study was approved by the Ethics Committee of the University of Aizu, and participants gave written consent. PCK 2026 data are pseudonymized and stay on the authors' machines. AOJ and CodeNet code is used only in public form, and AOJ user names are replaced by salted hashes before analysis. No participant program was executed; the model-only answers of Section~\ref{sec:modelonly} were run in a sandbox without network access against the test data that AOJ publishes, which were read from its test-data server without submitting any program to AOJ. The similarity analyses operate on source code; one supplementary analysis compiles programs without running them (Supplementary Section~S10), and the correctness of PCK 2026 programs is taken from existing scores of a frozen test oracle computed for the session's companion studies. Only aggregate results and code-free similarity tables are released.

\section{Results: Field Convergence (RQ2)}\label{sec:rq2}

The 13 PCK 2026 problems are compared with the 37 PCK-origin problems in CodeNet. For each problem $p$, the similarity $S_p$ is the set similarity~\eqref{eq:setsim} of its first accepted solutions, with at most 21 solutions per problem in both groups. The two groups are compared by the difference of their medians over problems,
\begin{equation}\label{eq:fieldgap}
\Delta_{\mathrm{field}} = \operatorname{median}_{p\in\mathcal{Q}_{\mathrm{PCK}}} S_p - \operatorname{median}_{p\in\mathcal{Q}_{\mathrm{CN}}} S_p,
\end{equation}
with a permutation test over problems (20,000 permutations of the group labels). The length-adjusted effect is the coefficient $\beta_1$ of
\begin{equation}\label{eq:fieldlen}
S_p = \beta_0 + \beta_1\,\mathbf{1}[p\in\mathcal{Q}_{\mathrm{PCK}}] + \beta_2\log(1+L_p) + \varepsilon_p,
\end{equation}
where $L_p$ is the median solution length of problem $p$ in tokens of the stripped view. Confidence intervals for $\Delta_{\mathrm{field}}$ and $\beta_1$ come from 5,000 bootstrap resamples of the problems within each group, and the $p$-value of $\beta_1$ from a Freedman--Lane residual permutation (20,000 permutations of the residuals of the model without the group indicator).

\begin{table}[t]
\setlength{\tabcolsep}{3.5pt}
\caption{Median problem-level similarity: PCK 2026 (13 problems, 217 solutions) vs.\ pre-AI CodeNet PCK-origin problems (37 problems, 777 solutions). Validated measures first.}\label{tab:field}
\footnotesize
\begin{tabular}{@{}rlrrrrrr@{}}
\toprule
\# & Measure & AUC & PCK 2026 & CodeNet & $\Delta$ & $p$ & Length-adj.\ $\Delta$ \\
\midrule
1 & Fine-tuned, stripped & 0.961 & 0.870 & 0.769 & +0.101 & $<$0.0001 & +0.113 \\
2 & Fine-tuned, stripped, own-centered & 0.961 & 0.719 & 0.626 & +0.094 & 0.0084 & +0.141 \\
3 & Fine-tuned, anonymized & 0.934 & 0.870 & 0.758 & +0.112 & $<$0.0001 & +0.115 \\
4 & Fine-tuned, anonymized, own-centered & 0.932 & 0.719 & 0.603 & +0.117 & 0.0014 & +0.160 \\
14 & Token TF-IDF, stripped & 0.703 & 0.535 & 0.344 & +0.191 & $<$0.0001 & +0.221 \\
15 & Token TF-IDF, stripped, own-centered & 0.710 & 0.404 & 0.238 & +0.166 & $<$0.0001 & +0.231 \\
\midrule
5 & Base, stripped & 0.606 & 0.923 & 0.753 & +0.170 & $<$0.0001 & +0.094 \\
6 & Base, stripped, own-centered & 0.605 & 0.608 & 0.287 & +0.322 & $<$0.0001 & +0.303 \\
7 & Base, anonymized & 0.545 & 0.923 & 0.751 & +0.172 & $<$0.0001 & +0.098 \\
8 & Base, anonymized, own-centered & 0.522 & 0.607 & 0.249 & +0.359 & $<$0.0001 & +0.326 \\
9 & Token TF-IDF, anonymized & 0.601 & 0.527 & 0.333 & +0.194 & $<$0.0001 & +0.226 \\
10 & Token TF-IDF, anonymized, own-centered & 0.610 & 0.396 & 0.217 & +0.179 & $<$0.0001 & +0.238 \\
11 & Syntax-tree TF-IDF & 0.552 & 0.542 & 0.299 & +0.243 & $<$0.0001 & +0.225 \\
12 & Subtree shapes & 0.625 & 0.409 & 0.247 & +0.162 & 0.0001 & +0.175 \\
13 & Dolos & 0.515 & 0.269 & 0.106 & +0.164 & 0.0003 & +0.177 \\
\bottomrule
\end{tabular}
\end{table}

PCK 2026 solutions are more alike than pre-AI solutions to problems of the same origin on all 15 measures (Table~\ref{tab:field}). With the primary measure (\#1), the median similarity is 0.870 for PCK 2026 and 0.769 for CodeNet ($\Delta_{\mathrm{field}}=+0.101$ in~\eqref{eq:fieldgap}, 95\% CI $[+0.074, +0.130]$; $\beta_1=+0.113$ in~\eqref{eq:fieldlen}, 95\% CI $[+0.084, +0.141]$; Freedman--Lane $p<0.0001$). Across the six validated measures, the gap is +0.09 to +0.19 (length-adjusted +0.11 to +0.23), and every $p$ is at most 0.0084.

The gap holds within languages. Restricted to C and C++ solutions, the gap is +0.102 with a 95\% CI of $[+0.074,$ $+0.135]$ (length-adjusted +0.119, $[+0.090,$ $+0.148]$), and restricted to C++, +0.101 (length-adjusted +0.118, $[+0.091, +0.144]$); Java solutions exist for all 13 PCK 2026 problems and for 13 of the 37 CodeNet problems, a different set, and their medians are 0.862 and 0.755. Resampling PCK 2026 participants and problems jointly, which accounts for participants who contribute to several problems, gives a 95\% interval of $[0.833, 0.892]$ for the PCK 2026 median, entirely above the CodeNet median.

The gap also holds against AOJ challenge problems of similar length. Each PCK 2026 problem was matched to the ten pre-cut AOJ challenge problems closest in median solution length. The PCK 2026 problem lies above all ten matches for 9 of the 13 problems, and the median difference from the matches is +0.079; matched to PCK-origin AOJ problems only, it lies above all ten for 10 of 13 problems (median difference +0.094). Against all 106 pre-cut AOJ challenge problems of PCK origin, with 21 randomly drawn C/C++ solutions per problem, the C/C++ solutions of PCK 2026 lie +0.108 higher (95\% CI $[+0.080, +0.128]$; length-adjusted +0.124, $[+0.098, +0.157]$; permutation $p<0.0001$), and against all 349 challenge problems +0.110 higher (length-adjusted +0.100, $[+0.080, +0.118]$).

Over all languages, the AI answers that the participants had in hand lie less than half as far above CodeNet as the accepted submissions; in C++, they do not differ detectably from fresh model output (Section~\ref{sec:modelonly}). The \emph{answer in hand} of a participant--problem unit is the last AI code answer received before the accepted submission (Section~\ref{sec:rq4}); the answers in hand of the 173 units with one, which are model output as the participants received it, have a median problem similarity of 0.813, +0.043 above CodeNet (95\% CI $[+0.020, +0.088]$; permutation $p=0.047$), while the accepted submissions in the same data lie at 0.867 (+0.098, $[+0.069, +0.127]$). Section~\ref{sec:modelonly} compares them with \emph{model-only answers}, which were sampled from the same models without participants.

\begin{figure}[t]
\centering
\includegraphics[width=0.6\linewidth]{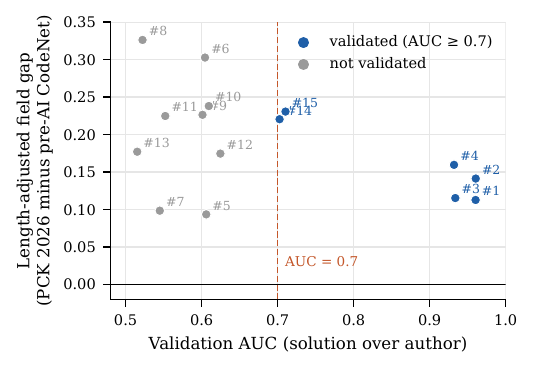}
\caption{Validation AUC and length-adjusted field gap (PCK 2026 minus pre-AI CodeNet) for the 15 measures. All measures show a gap; the validated measures (AUC $\geq$ 0.7) show the gap observed under the author-controlled representations.}\label{fig:gap}
\end{figure}

\begin{figure}[t]
\centering
\includegraphics[width=\linewidth]{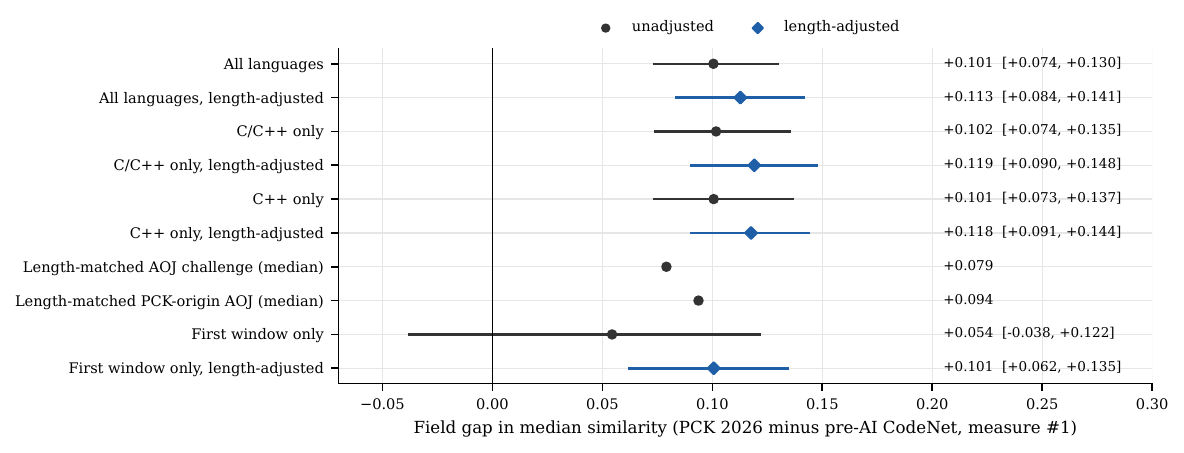}
\caption{Field gap (PCK 2026 minus pre-AI CodeNet, measure \#1) under alternative comparisons, with 95\% bootstrap intervals where available: unadjusted and length-adjusted gaps for all languages, C/C++, and C++; the median difference from length-matched AOJ problems; and the gaps when every program is cut to its first 510-token window.}\label{fig:robust}
\end{figure}

The field gap differs between measures with different validation performance (Figure~\ref{fig:gap}). The fine-tuned model reads the PCK 2026 solutions as less alike than the base model does (0.870 vs.\ 0.923), while the CodeNet value barely changes (0.769 vs.\ 0.753). A possible reading is that part of what the base model sees as shared in PCK 2026 is surface form, which the primary measure discounts; in any case, the similarity gap persists under the author-controlled measure (+0.101). PCK 2026 lies above CodeNet in 200 of 200 size-matched resamples. PCK 2026 solutions are longer (median 523 tokens, against 292), and 52\% of them span more than one 510-token window, against 20\% of the CodeNet solutions. When every program is cut to its first window, the median gap falls to +0.054 (95\% CI $[-0.038, +0.122]$; permutation $p=0.015$), while the length-adjusted gap remains +0.101 ($[+0.062, +0.135]$). Averaging over windows does not make long programs more alike: among the pre-AI AOJ solutions (before side), pairs in which both programs span several windows are less alike than pairs of single-window programs of similar length (within-problem regression with a quadratic in log length: $-0.041$, 95\% CI $[-0.052, -0.031]$, on the challenge problems; $-0.028$, $[-0.043, -0.012]$, on the course problems). Restricted to pairs of single-window programs, the field gap is +0.086 ($[+0.051, +0.122]$; permutation $p=0.008$), and with the CodeNet pairs reweighted to the length distribution of the PCK 2026 pairs it is +0.110 ($[+0.075, +0.133]$). Figure~\ref{fig:robust} collects the field gap across these analyses. Stripping removed more code from the CodeNet than from the PCK 2026 solutions (mean share kept 0.935 against 0.999); restricted to pairs of programs from which stripping removed nothing (211 of the 217 PCK 2026 and 520 of the 777 CodeNet solutions), the length-adjusted gap is +0.108 ($[+0.076, +0.140]$). Under the raw view, with identifiers, comments, and layout kept, the fine-tuned model gives a gap of +0.089 (length-adjusted +0.108; both permutation $p<0.0001$), so the gap does not arise from anonymization or stripping. The gaps on compiled representations and those of the syntax-tree and Dolos measures without files that fail to parse are given in Supplementary Section~S10.

\section{Results: Same Problems Before and After ChatGPT (RQ3)}\label{sec:rq3}

The AOJ analysis follows an analysis plan fixed before any AOJ code was analyzed (Supplementary Section~S1, with its deviations). For each problem, the similarity of up to 25 first accepted solutions per side (equal $n$ per side, $n\geq15$; solutions shorter than 20 tokens or without \texttt{main} excluded) is computed with measure \#1. With $B_p$ and $A_p$ the before and after solutions of problem $p$, the per-problem change is
\begin{equation}\label{eq:delta}
\Delta_p = S(A_p) - S(B_p),
\end{equation}
and the primary statistic is $\hat{\Delta}=\operatorname{median}_p \Delta_p$ over the $P$ analyzed problems. Its two-sided sign-flip $p$-value draws independent signs $\sigma_p\in\{-1,+1\}$ with equal probability,
\begin{equation}\label{eq:signflip}
p = \frac{1 + \#\{m\le M : |\operatorname{median}_p \sigma^{(m)}_p\Delta_p| \ge |\hat{\Delta}|\}}{1+M},\qquad M=20{,}000,
\end{equation}
and its 95\% confidence interval is the percentile interval of 5,000 bootstrap resamples of the problems. For experience reweighting, each after-side solution $i$ in experience quintile $q(i)$ of the before side receives the weight
\begin{equation}\label{eq:expw}
w_i = \frac{\pi^{B}_{q(i)}}{\pi^{A}_{q(i)}},
\end{equation}
where $\pi^{B}_q$ and $\pi^{A}_q$ are the shares of before and after solutions in quintile $q$, and a pair $(i,j)$ enters $S(A_p)$ with weight $w_iw_j$. The pair-level model regresses the similarity $s_{ij}$ of each pair on the side, length, and experience with problem fixed effects $\alpha_p$,
\begin{equation}\label{eq:fe}
s_{ij} = \alpha_p + \beta\,\mathbf{1}[\text{after}] + \gamma_1\log(1+\bar{L}_{ij}) + \gamma_2\log(1+\bar{X}_{ij}) + \varepsilon_{ij},
\end{equation}
where $\bar{L}_{ij}$ and $\bar{X}_{ij}$ are the pair's mean length and prior solved problems, with problem-clustered (CR1) standard errors. Diversity is measured with the Vendi score~\cite{friedman2022vendi} per solution,
\begin{equation}\label{eq:vendi}
V(G) = \frac{1}{|G|}\exp\Big(-\sum_{k}\lambda_k\log\lambda_k\Big),
\end{equation}
where $\lambda_k$ are the eigenvalues of $\mathbf{K}/|G|$ and $\mathbf{K}$ is the cosine kernel matrix of $G$. Adjustments are grouped into families with Holm correction~\cite{holm1979simple}, and all combinations of measures, problem sets, thresholds, and adjustments form a specification curve~\cite{simonsohn2020specification}.

\begin{table}[t]
\setlength{\tabcolsep}{3.5pt}
\caption{AOJ before/after ChatGPT: median per-problem change in similarity (after minus before), measure \#1 unless stated. Challenge and course problems are separate studies.}\label{tab:aoj}
\small
\begin{tabular}{@{}lrrrrrr@{}}
\toprule
& \multicolumn{3}{c}{Challenge} & \multicolumn{3}{c}{Course} \\
\cmidrule(lr){2-4}\cmidrule(lr){5-7}
Analysis & Problems & Median $\Delta$ & $p$ & Problems & Median $\Delta$ & $p$ \\
\midrule
Primary & 349 & +0.001 & 0.55 & 240 & +0.001 & 0.73 \\
\quad 95\% CI & & $[-0.004, +0.006]$ & & & $[-0.006, +0.008]$ & \\
$\geq$50 solvers per side & 109 & +0.002 & 0.49 & 224 & +0.002 & 0.50 \\
PCK-origin problems & 106 & $-0.000$ & 1.00 & -- & -- & -- \\
PCK + JOI problems & 154 & +0.006 & 0.18 & -- & -- & -- \\
Experience reweighted & 349 & $-0.003$ & 0.38 & 240 & +0.001 & 0.62 \\
Returning solvers only & 166 & $-0.004$ & 0.12 & 28 & $-0.008$ & 0.46 \\
Fixed-effects model (coef.)\textsuperscript{a} & 349 & $-0.001$ & -- & 240 & $-0.002$ & -- \\
Length-adjusted & 349 & +0.002 & 0.41 & 240 & +0.002 & 0.78 \\
Duplicates removed & 349 & +0.001 & 0.55 & 240 & +0.001 & 0.70 \\
After window of 36 months & 330 & $-0.001$ & 0.83 & 228 & $-0.000$ & 0.96 \\
Vendi score per solution & 349 & $-0.001$ & 0.38 & 240 & +0.001 & 0.42 \\
\midrule
Validated runs / median $\Delta$ & \multicolumn{3}{c}{168 / +0.000} & \multicolumn{3}{c}{60 / +0.002} \\
\bottomrule
\multicolumn{7}{@{}l}{\footnotesize \textsuperscript{a} Coefficient only (Section~\ref{sec:limitations}).}
\end{tabular}
\end{table}

\subsection{Challenge Problems}
Across the 349 challenge problems that meet the sample-size rule (27 of 376 fell below $n=15$ per side after exclusions; samples and exclusions in Supplementary Section~S2), the similarity of accepted public C/C++ solutions shows a median change close to zero after 30 November 2022 (Table~\ref{tab:aoj}). With measure \#1, the median per-problem difference~\eqref{eq:delta} is $\hat{\Delta}=+0.001$ (95\% CI $[-0.004, +0.006]$; sign-flip $p=0.55$ in~\eqref{eq:signflip}), and 51.3\% of problems show a positive difference. Resampling problems and solvers jointly (2,000 two-way bootstrap resamples; a pair is weighted by the multiplicities of its two solvers), which accounts for the 3,179 solvers who contribute to a median of two and at most 139 problems, widens the interval to $[-0.012, +0.011]$. The PCK-origin subset ($-0.000$), the PCK and JOI subset (+0.006, $p=0.18$), and the problems with at least 50 solvers per side (+0.002) yield similarly small median estimates. Reweighting the after side to the experience distribution of the before side~\eqref{eq:expw} gives $-0.003$, and the fixed-effects model~\eqref{eq:fe} gives $\beta=-0.001$; restricted to solvers active on both sides, the change is $-0.004$ ($p=0.12$; Holm-adjusted 0.24), of the same sign as the pre-AI drift on the same problems. Length adjustment (the intercept of a regression of $\Delta_p$ on the change in log median length), duplicate removal, and the Vendi score~\eqref{eq:vendi} leave the median change close to zero. With the after window shortened to the length of the before window (36 months, solutions submitted up to 29 November 2025), the median change is $-0.001$ (95\% CI $[-0.006, +0.004]$; $p=0.83$; 330 problems).

The distribution of the per-problem changes is symmetric around zero: the mean is +0.000, the 10\% trimmed mean $-0.000$, and the interquartile range $[-0.025, +0.023]$. Changes above +0.02 occur on 27.8\% of problems and below $-0.02$ on 28.7\%; above +0.05 on 7.7\% and below $-0.05$ on 7.7\%. At the pre-AI fake cut of 2018 on the same problems, the corresponding shares are 26.9\% and 30.6\%, and 9.7\% and 10.4\%, and the 95th percentile of the absolute change is 0.069, against 0.073 at the real cut. Year by year (Figure~\ref{fig:timeline}a; same-year pairs against those of 2021, the last full year before the cut, on problems with at least five solutions in both years), the median change is +0.003 in 2020 and $-0.004$ in 2022 before the cut, and +0.004 in 2023, $-0.013$ in 2024 (95\% CI $[-0.021, -0.005]$), +0.006 in 2025, and $-0.004$ in 2026 (53 problems) after it; only the 2024 interval excludes zero, and that change is negative.

\begin{figure}[t]
\centering
\includegraphics[width=\linewidth]{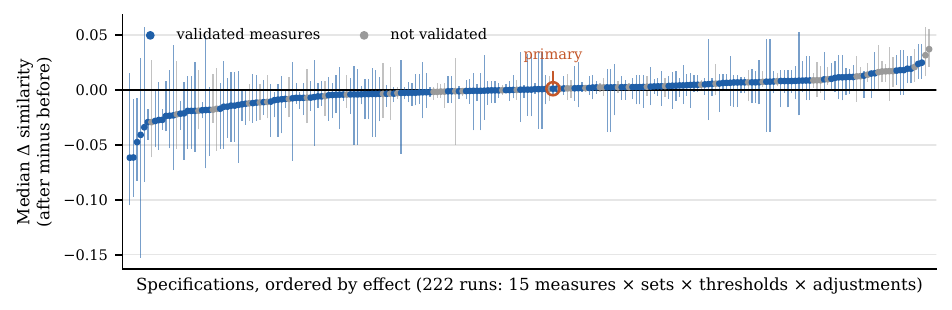}
\caption{Specification curve of the AOJ challenge study: median per-problem change with 95\% bootstrap intervals for each specification, ordered by effect. The primary specification is circled.}\label{fig:speccurve}
\end{figure}

Of the 234 planned specifications, 222 carry values (12 have too few problems with returning solvers). Over the 168 runs with validated measures, the median effect is +0.000, and 50\% have the sign of the primary result; per validated measure, the median effect lies between $-0.011$ (\#2) and +0.003 (\#3) (Figure~\ref{fig:speccurve}); Supplementary Section~S3 lists every measure, set, and adjustment. Measures that fail the validation give slightly larger positive medians, up to +0.011 for the own-centered base model on the anonymized view. By contest kind, JOI problems show a positive change (+0.020, 48 problems) and ICPC problems do not ($-0.001$, 186 problems). The planned yearly, subgroup, and model results are given in full in Supplementary Section~S4.

\subsection{Course Problems}
The same analysis on the 245 course problems (240 analyzed) gives the same answer: a median difference of +0.001 (95\% CI $[-0.006, +0.008]$; $p=0.73$; 51.3\% positive), with every adjustment close to zero (Table~\ref{tab:aoj}); resampling problems and solvers jointly gives $[-0.009, +0.010]$. The interquartile range of the per-problem changes is $[-0.020, +0.023]$, with 28.3\% of problems above +0.02 and 24.6\% below $-0.02$. With the after window of 36 months, the median change is $-0.000$ ($[-0.006, +0.006]$; $p=0.96$; 228 problems). Year by year against 2021, the median change lies between $-0.004$ and +0.008 in every year from 2020 to 2026, and every interval includes zero (Figure~\ref{fig:timeline}a). Over the 60 validated specifications, the median effect is +0.002.

\subsection{Magnitude}
\begin{figure}[t]
\centering
\includegraphics[width=\linewidth]{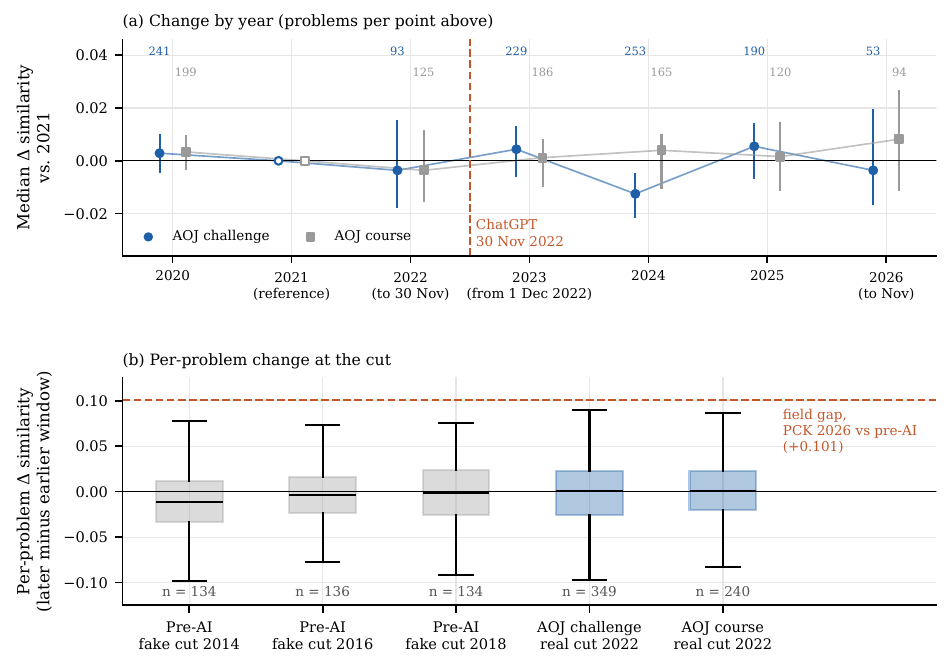}
\caption{Change in similarity of AOJ solutions (measure \#1). (a)~Median per-problem change of same-year pairs against 2021, the last full year before the release of ChatGPT, with 95\% problem-bootstrap intervals; numbers give the problems per point (at least five solutions in both years); the weeks of December 2022 after the cut are counted in 2023. (b)~Per-problem change at pre-AI fake cuts on the same challenge problems (CodeNet) and at the real cut (AOJ challenge and course problems); the dashed line marks the field gap between PCK 2026 and pre-AI CodeNet for scale.}\label{fig:timeline}
\end{figure}

As a descriptive scale reference, the upper confidence limit for the median change among the eligible AOJ challenge problems (+0.006) is about 6\% of the cross-setting field gap (+0.101), and the upper limit of the joint problem and solver bootstrap (+0.011) about 11\%. On the algorithm scale of Section~\ref{sec:measure}, the field gap is about 1.7 times the difference between same-algorithm and different-algorithm pairs on DivAlgo (0.058), and the AOJ upper limits are 0.11 (challenge) and 0.13 (course) times that difference. The two quantities come from different designs: the field gap compares two sets of problems, and the AOJ change compares each problem with itself over time. Figure~\ref{fig:timeline} places the per-problem changes at the real cut next to the pre-AI fake cuts on the same challenge problems: the distributions at the real cut are centered on zero and have the spread of the pre-AI windows.

The upper limit can also be translated into the share of solvers who could have converged as strongly as in the logged session. The translation is a conditional sensitivity analysis: it holds under a model of how converged solvers would change the similarity of a problem. In an idealized large population, suppose a share $q$ of the after-side solvers of a problem write solutions whose similarity to each other is raised by the field gap $G=0.101$. Because the set similarity~\eqref{eq:setsim} is a mean over pairs, the similarity of the problem then rises by
\begin{equation}\label{eq:dilution}
\Delta(q) = \begin{cases} q^{2}G & \text{if their similarity to the other solvers is unchanged,}\\ qG & \text{if it is raised by } G/2. \end{cases}
\end{equation}
With the upper limit $U=+0.0063$ of the challenge study, $\Delta(q)>U$ once $q$ exceeds $\sqrt{U/G}=0.250$ in the first case and $U/G=0.063$ in the second; the course study gives 0.275 and 0.076. Over the 95\% interval of the field gap ($[+0.074, +0.130]$), the challenge thresholds range from 4.8\% to 8.5\% and from 22.0\% to 29.2\%, and with the upper limit of the joint problem and solver bootstrap (+0.011) they are 11.0\% and 33.2\%. Under the model~\eqref{eq:dilution}, had more than 6.3\% to 25.0\% of the challenge solvers converged as the session participants did, the median change would lie above the interval observed.

\section{Results: Where the Similarity Arises and Its Source (RQ4)}\label{sec:rq4}

\subsection{Answers in Hand vs.\ Accepted Submissions}
\begin{figure}[t]
\centering
\includegraphics[width=0.6\linewidth]{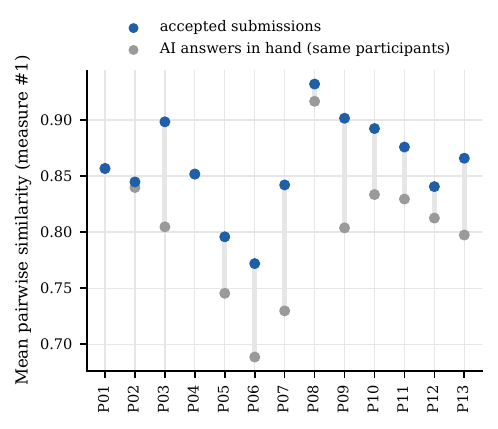}
\caption{Mean pairwise similarity (measure \#1) of the AI answers that participants received and of the same participants' accepted submissions, per PCK 2026 problem.}\label{fig:mechanism}
\end{figure}

For each participant and problem, the \emph{answer in hand} is the last AI answer that contained a code block in the language family of the participant's first accepted submission and arrived before that submission. Each participant therefore contributes at most one answer and one submission per problem; 173 of the 217 participant--problem units have an answer in hand, from all 21 participants. For problem $p$, with $\mathcal{A}_p$ these answers and $\mathcal{U}_p$ the participants who received them, the mechanism contrast is
\begin{equation}\label{eq:mech}
d_p = S(\mathcal{A}_p) - S\big(\{\text{accepted submissions of } u\in\mathcal{U}_p\}\big),
\end{equation}
tested with the sign-flip test~\eqref{eq:signflip} over problems. Accepted submissions are more alike than the answers the same people had in hand (Figure~\ref{fig:mechanism}). With measure \#1, the median similarity is 0.857 for the accepted submissions of these participants (all languages) and 0.813 for the answers (median $d_p=-0.050$ in~\eqref{eq:mech}); the answers are more alike on none of the 13 problems (exact sign-flip $p=0.016$). The result holds with own-centering (0.717 vs.\ 0.642), with the anonymized view (\#3), and with the base model (\#5: 0.914 vs.\ 0.869; answers more alike on 2 of 13 problems).

\begin{figure}[t]
\centering
\includegraphics[width=0.75\linewidth]{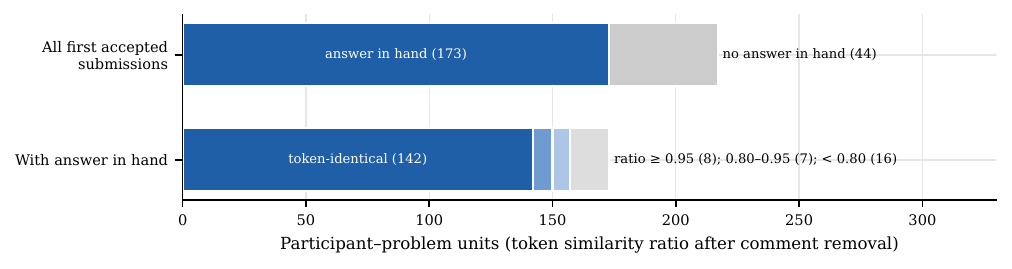}
\caption{Correspondence of the 217 first accepted PCK 2026 submissions with the answer in hand (the last AI code answer in the same language family received before the submission): units with and without an answer in hand, and, among the 173 units with one, the token-level correspondence after comment removal.}\label{fig:tokens}
\end{figure}

Most accepted submissions with an answer in hand correspond token for token to it (Figure~\ref{fig:tokens}). After comment removal, the accepted submission is token-identical to the participant's answer in hand in 142 of the 173 units (82.1\%), and the token sequences have a similarity ratio of at least 0.95 in 86.7\% (median 1.00). The embedding agrees: the cosine is at least 0.98 in 151 units, 149 of which also have a token ratio of at least 0.95. On these 151 units, answers and submissions have the same similarity (both 0.867), so the higher similarity of the submissions arises from the units in which the accepted program differs from the last code answer received before it. The 44 units without an answer in hand had no code answer in the submission's language family before the first accepted submission; they are not classified as unassisted.

\subsection{Along the Session}
\begin{figure}[t]
\centering
\includegraphics[width=\linewidth]{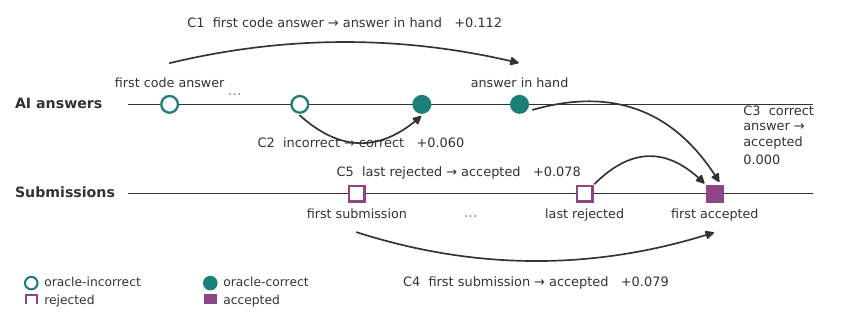}
\caption{Points of the PCK 2026 process for one participant on one problem and the five paired contrasts of Table~\ref{tab:path} (C1--C5), with the median per-problem difference of each (circles: AI code answers; squares: submissions; filled: oracle-correct answer or accepted submission). Each contrast compares the similarity across participants at two points, per problem; the correctness of AI answers comes from the frozen test oracle, and C3 compares the participants' oracle-correct answers with their accepted submissions.}\label{fig:session}
\end{figure}
To locate where the similarity arises, sets of programs at different points of the process are compared for the same participants. Figure~\ref{fig:session} shows these points and the contrasts between them. For two such sets $X$ and $Y$, with $X_p(u)$ and $Y_p(u)$ the program of participant $u$ in each, and $\mathcal{U}_p$ the participants with a program in both, the paired contrast is
\begin{equation}\label{eq:path}
d_p(X, Y) = S\big(\{Y_p(u)\}_{u\in\mathcal{U}_p}\big) - S\big(\{X_p(u)\}_{u\in\mathcal{U}_p}\big),\qquad |\mathcal{U}_p|\geq 3,
\end{equation}
summarized by its median over problems with a bootstrap interval and an exact sign-flip test over all $2^{P}$ sign assignments (the statistic of~\eqref{eq:signflip} without sampling). For $P$ distinct nonzero differences, the smallest attainable two-sided $p$-value of this median test is $2^{-(P-1)/2}$ (0.016 for 13 problems and 0.031 for 11), so with Holm correction over the five contrasts, which form one family, no adjusted value can fall below 0.078. The contrasts are therefore reported descriptively, with the number of problems on each side as the evidence for their direction, and the tests accompany these counts. The sets are each participant's first code answer and answer in hand on a problem; the last oracle-incorrect and last oracle-correct answer among the 587 logged answers that contained a runnable program after a failed submission, scored with the frozen test oracle of the session's companion studies (180 of 587 correct); and each participant's first, last rejected, and accepted submission to a problem (1,047 submissions).

\begin{table}[t]
\caption{Similarity at points of the PCK 2026 process (measure \#1): paired contrasts~\eqref{eq:path} with the same participants on both sides. $p$: exact sign-flip test of the median; Holm: adjusted over the five contrasts; higher/lower/zero: problems with a positive, negative, or exactly zero difference. In C3, the two sets are identical programs on 7 of the 13 problems, so the interval has zero width.}\label{tab:path}
\footnotesize
\setlength{\tabcolsep}{3.5pt}
\resizebox{\linewidth}{!}{%
\begin{tabular}{@{}llrrrcrr@{}}
\toprule
$X$ & $Y$ & $S(X)$ & $S(Y)$ & Median $d_p$ [95\% CI] & Higher/lower/zero & $p$ & Holm \\
\midrule
First code answer & Answer in hand & 0.729 & 0.815 & +0.112 $[+0.083, +0.173]$ & 13/0/0 & 0.016 & 0.078 \\
Incorrect answer & Correct answer & 0.793 & 0.873 & +0.060 $[+0.006, +0.115]$ & 9/2/0 & 0.031 & 0.078 \\
Correct answer & Accepted submission & 0.873 & 0.876 & 0.000 $[0.000, 0.000]$ & 3/3/7 & 1.00 & 1.00 \\
First submission (rejected) & Accepted submission & 0.793 & 0.848 & +0.079 $[+0.044, +0.137]$ & 13/0/0 & 0.016 & 0.078 \\
Last rejected submission & Accepted submission & 0.800 & 0.848 & +0.078 $[+0.032, +0.106]$ & 12/1/0 & 0.016 & 0.078 \\
\bottomrule
\end{tabular}}
\end{table}

\begin{figure}[t]
\centering
\includegraphics[width=\linewidth]{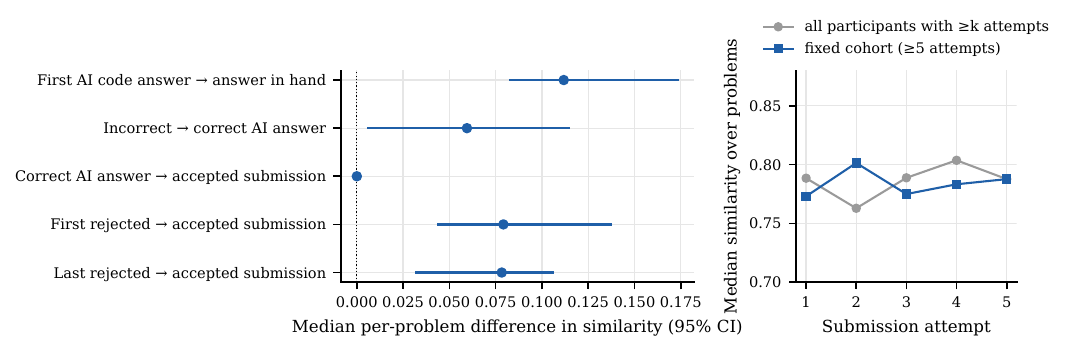}
\caption{Left: paired contrasts of Table~\ref{tab:path} (median per-problem difference with 95\% bootstrap interval). Right: median similarity over problems by submission attempt, for all participants with at least $k$ attempts and for the fixed cohort of units with at least five attempts.}\label{fig:process}
\end{figure}

Descriptively, similarity is higher at later and correct points of the process (Table~\ref{tab:path}). The answer in hand is more alike across participants than the first code answer the same participants received on the problem, on all 13 problems (+0.112); in 40 of the 173 units the first answer was also the last. Oracle-correct answers are more alike than incorrect ones (+0.060, 9 of 11 problems), and accepted submissions do not differ from the correct answers of the same participants: on 7 of the 13 problems the two sets are identical programs, so the difference is exactly zero and the bootstrap interval has zero width; the other six differences lie between $-0.001$ and +0.023. Accepted submissions are more alike than the same participants' first rejected (+0.079, 13 of 13 problems) and last rejected submissions (+0.078, 12 of 13); 13.9\% of the last rejected submissions are correct on the oracle. With the median test, each of the four positive contrasts has an exact $p$-value of 0.016--0.031 and a Holm-adjusted value of 0.078, the smallest value this test can reach over five contrasts. The exact tests of the mean difference and of the signs are given in Supplementary Section~S8. Similarity shows no consistent increase across attempts (Figure~\ref{fig:process}): the median over problems is 0.788, 0.763, 0.789, 0.804, and 0.788 for the first to fifth submission of the participants who made that many, and in a fixed cohort of the 89 participant--problem units with at least five submissions it is 0.773, 0.801, 0.775, 0.783, and 0.788 (attempt five minus attempt one: $-0.004$, 95\% CI $[-0.041, +0.034]$; 144 units with at least three submissions: +0.006, $[-0.032, +0.032]$).

\subsection{Same vs.\ Different Provider and Model}
If convergence came from people using the same assistant, pairs of solvers who used the same provider or model alias should be more alike than pairs who used different ones. With $\mathcal{S}$ and $\mathcal{D}$ the same-language pairs of accepted submissions to the same problem whose solvers' dominant providers are the same or different, the source statistic is
\begin{equation}\label{eq:source}
T = \frac{1}{|\mathcal{S}|}\sum_{(i,j)\in\mathcal{S}} s_{ij} - \frac{1}{|\mathcal{D}|}\sum_{(i,j)\in\mathcal{D}} s_{ij},
\end{equation}
and its $p$-value comes from 5,000 permutations of the provider labels within problems; the model alias is tested in the same way. Confidence intervals come from 5,000 bootstrap resamples of problems and, separately, of participants. Of the 217 first accepted solutions, 151 have OpenAI as the dominant provider, 34 Anthropic, and 3 Google; the other 29 come from participant--problem units without any AI request; one model alias accounts for 144. Same-provider and same-alias pairs show no detectable increase in similarity: with measure \#1, $T=-0.007$ (383 same-provider vs.\ 164 different-provider pairs; $p=0.61$; 95\% CI $[-0.027, +0.021]$ over problems and $[-0.039, +0.025]$ over participants), and for the alias $T=-0.003$ (348 vs.\ 199 pairs; $p=0.80$; $[-0.024, +0.023]$ and $[-0.034, +0.023]$). The own-centered and anonymized variants of the fine-tuned measure agree (all $p\geq0.60$).

\subsection{Model Output Without Participants}\label{sec:modelonly}
To separate the similarity of model output from the session's process, the three model aliases that supplied most answers in the session (gpt-4o for 162 of the 216 participant--problem units with at least one AI request, solved or not, claude-haiku-4.5-low for 32, and gemini-3.1-flash-lite-low for 8) were each asked 21 times per problem, without participants, for a complete C++ program, with the session's problem PDF attached and the session's settings for each alias (819 answers, all of which contain code). The answers were processed like the field solutions, and the three models were weighted by their shares of these 202 units. Under measure \#1, the model-only answers have a median problem similarity of 0.846 (gpt-4o 0.840, Claude Haiku 4.5 0.899, Gemini Flash-Lite 0.913), +0.077 above the pre-AI CodeNet C++ solutions (95\% CI $[+0.040, +0.112]$; permutation $p=0.0005$). The C++ answers in hand lie at the level of the model-only answers (per-problem difference $-0.013$, $[-0.074, +0.027]$; higher on 4 of 13 problems), and the 129 accepted C++ submissions lie above it (0.867; +0.025, $[+0.001, +0.045]$; higher on 10 of 13 problems; sign-flip $p=0.18$). The accepted submissions are less similar to the model-only answers than to each other (0.748 against 0.867; lower on 12 of 13 problems).

The model-only answers were then judged in a sandbox without network access against all test cases that the AOJ test-data server lists for the 13 problems (AOJ 4096--4108; 405 cases), with the official time and memory limits. Of the 819 answers, 223 are correct: 42 of 273 from gpt-4o (15.4\%), 72 of 273 from Claude Haiku 4.5 (26.4\%), and 109 of 273 from Gemini Flash-Lite (39.9\%). Correct answers exist for problems 1 to 8 only; no model solved problems 9 to 13 in a single request. Restricted to correct answers, with the session weights renormalized over the models that have correct answers on a problem, the model-only answers have a median problem similarity of 0.853 (+0.083 above CodeNet, 95\% CI $[+0.059, +0.175]$; 7 problems with at least two correct answers), and the accepted submissions are not detectably more alike than they are (per-problem difference $-0.008$, $[-0.023, +0.031]$; higher on 3 of 7 problems). The similarity of the accepted submissions to the correct model answers does not differ detectably from their similarity to each other (0.850 against 0.867; difference $-0.006$, $[-0.028, +0.013]$; lower on 5 of 8 problems). On the same eight problems, all model answers give the earlier pattern (submissions higher on 6 of 8; submissions closer to each other than to the model answers on 7 of 8), so the restriction to these eight problems alone does not produce the change (Supplementary Section~S10).

\subsection{PCK 2026 on the AOJ Scale}
On measure \#1, the median AOJ challenge problem has a similarity of 0.761 before the cut and 0.756 after it, close to the pre-AI CodeNet value for PCK-origin problems (0.769). The PCK 2026 median (0.870) lies above 96.8\% of AOJ challenge problems both before and after the cut, and above 87.1\% of course problems on both sides. PCK 2026 lies about as far above the 106 pre-cut challenge problems of PCK origin (+0.108) as above all 349 challenge problems (+0.110; Section~\ref{sec:rq2}), so the placement does not arise from the contest of origin.

\section{Discussion}\label{sec:discussion}

\subsection{Field Convergence and Temporal Stability on AOJ}
The two settings give different answers. Where AI use was logged and assistance was available to every participant, accepted solutions were more alike than pre-AI solutions (+0.101 with the primary measure), also within languages and against length-matched judge problems, and PCK 2026 lies above about 97\% of AOJ challenge problems on both sides of the cut. On the public judge, the median within-problem change of public C/C++ solutions after the release of ChatGPT was close to zero in both the challenge and the course set, and the changes were distributed symmetrically, with the spread of the pre-AI windows; under the conditional model~\eqref{eq:dilution}, the upper confidence limit of the median change corresponds to convergence of the session's strength among 6.3\% to 25.0\% of the solvers (11.0\% to 33.2\% with the joint problem and solver bootstrap). Three explanations are consistent with this pattern. In the session, every participant could ask an assistant from the first request, whereas on AOJ an unknown share of solvers used AI, so a strong effect among them would be diluted by those who did not. The four-hour time limit and a single shared set of problems may lead participants to accept the first working answer. And the session's problems may invite more uniform solutions under assistance than the mix of AOJ problems.

Two results of the supplementary analyses depart from this pattern (Supplementary Sections~S3 and~S4). In the course study, the fine-tuned model on the anonymized view shows small positive changes (+0.006 uncentered and +0.014 own-centered, measures \#3 and \#4) that keep their size under experience reweighting, length adjustment, and duplicate removal, whereas the same model on the stripped view and the token TF-IDF measures on the stripped view show no detectable change. The two views differ only in the functions, macros, and type definitions that \texttt{main} never references, so the change on the course problems points to unused template code rather than to the solutions. In the planned yearly analysis, which compares the solutions of each year after the cut with the whole before side, the challenge problems change by +0.005 in 2023, $-0.009$ in 2024, +0.004 in 2025, and +0.022 in 2026 ($p=0.006$ before correction, 73 problems), with no monotone trend over the years (Spearman $\rho=+0.01$). The course problems rise from +0.001 in 2023 to +0.020 in 2026 ($p=0.037$ before correction, 111 problems). A trend test on the full set of 376 challenge problems, which compares random sets of ten solutions per problem from each of the four years after the cut with the whole before side, gives a median slope per problem of $-0.000$ per year (95\% CI $[-0.005, +0.003]$; 141 problems with at least three years), and the half-yearly slope after the cut does not differ from the slope over the last four half-years before it (+0.001, $[-0.001, +0.010]$; $p=0.31$; 53 problems). The 2026 values are the only pattern in the AOJ data that points toward growing similarity; a later data cut can show whether it continues.

The results provide a possible explanation for differences across earlier studies. The repository study found no uniform homogenization~\cite{marchezan2026homogenize}, and the lab study found convergence where an assistant was used~\cite{saghi2026likepath}. Both fit the pattern observed here: higher similarity where AI assistance is used, and little change when a population is observed as a whole.

\subsection{What Validation Adds}
The choice of measure changes the answer to the homogenization question. In the AOJ specification curve, the validated measures on the stripped view are symmetric around zero: on the challenge problems, 6 of 112 specifications have a 95\% interval above zero and 7 below, and on the course problems none of 40 lies on either side. The measures that are not validated lean one way: 12 of 54 challenge and 13 of 18 course specifications have an interval above zero, and none below. The fine-tuned model on the anonymized view, which keeps unused template code, shows the same lean on the course problems (16 of 20 above, none below), so template code alone is enough to produce an apparent convergence. The calibration (Section~\ref{sec:calib}) shows the same mechanism under control: one shared unused template raises this measure by +0.049, the base model on the anonymized view by +0.188, and measure \#1 by +0.008. A study that used one of these measures would report homogenization on the online judge; the primary measure does not. The pattern does not depend on the threshold of 0.7: across the 15 measures, the validation AUC is negatively correlated with the share of a measure's challenge specifications whose interval lies above zero (Spearman $\rho=-0.86$) and with the primary median change on the course problems ($\rho=-0.53$); the correlations with the primary challenge change and with the course share have the same sign ($-0.36$ and $-0.37$) (Supplementary Section~S10). At the same time, the primary measure is sensitive: it detects a gap of +0.101 between the field settings, so the near-zero AOJ change does not arise from a measure that is insensitive to differences of that size.

\subsection{Similarity Along the Session and Model Output}
Within the session, similarity was higher in the answers in hand than in the first AI answers (13 of 13 problems), in correct than in incorrect answers (9 of 11), and in accepted than in rejected submissions (13 of 13 against the first and 12 of 13 against the last rejected submission), but it did not increase with the number of attempts as such. Most accepted programs were token-identical to the last code answer the participant had received. The pattern is consistent with correctness as the common factor: participants kept asking until an answer passed, correct answers to a problem resembled each other more than incorrect ones, and the judge kept the correct variants. The higher similarity of accepted submissions than of the answers in hand comes from the minority of units in which the accepted program was not the last code answer. The model-only answers lie +0.077 above pre-AI solutions, about four fifths as far as the accepted C++ submissions (+0.098). The answers the participants had in hand lie lower (+0.043 over all languages, less than half of the gap) and do not differ detectably from the model-only answers problem by problem ($-0.013$ in C++, with an interval that includes zero). Against all model-only answers, the accepted submissions are slightly more alike (10 of 13 problems) and closer to each other than to the model answers; against the correct model answers, neither difference is detectable. The results are consistent with selection of correct answers as an important contributor to the session's similarity: on the problems that single requests solved, the accepted submissions show no detectable additional similarity relative to correct model output, and the participants reached correct programs through repeated requests and the judge, while a single request gave a correct program for 15\% to 40\% of the answers and for none of the five hardest problems. Same-provider pairs were not more alike than different-provider pairs, so the observed pattern extends across provider groups.

\subsection{Implications}
\emph{For researchers}, similarity measures should be validated against author effects, and template code removed, before they are used to compare populations of programs: on the online judge, measures without this validation report convergence that the primary measure does not show. The validation protocol is cheap to run, and the fine-tuned measure can be reused.

\emph{For educators and contest organizers}, accepted solutions in the observed AI-permitted session were markedly more alike than pre-AI solutions, and most of them were token-identical to an AI answer. A plagiarism detector reached an AUC of 0.515 on the author-controlled task, and thresholds calibrated on pre-AI submissions flag more pairs when solutions are more alike. Similarity in such settings characterizes shared program features; an assessment of misconduct requires evidence of how the code was produced, such as the logged AI use of this study.

\emph{For software engineering research and practice}, the author confound is not specific to contests. Industrial code shares project templates, scaffolding, generated boilerplate, and team conventions, so a similarity study of repositories that does not separate the author or the team from the task can report convergence, or clones, that reflects shared templates rather than shared solutions. The protocol may apply wherever the same task is solved by several developers and the same developer solves several tasks: implementations of the same issue, interface, or coding exercise against other work by the same developers. Template stripping corresponds to removing unreachable project scaffolding before comparison. Where AI-assisted code does converge, as in the session, a defect in a common AI answer can recur across independently written programs, which matters for code review and for the management of clones that arise without copying between developers.

\emph{For platform and tool builders}, platform data without AI-use labels can bound the share of solvers who converge under stated assumptions, as the AOJ study does, but cannot locate them. Recording AI use per submission makes homogenization measurable, and the effect of different assistants on the diversity of what learners submit can then be measured with the protocol of this study.

\subsection{Directions for Further Work}
Two subgroup results stand out descriptively: JOI problems showed a positive change (+0.020, 48 problems), and solutions from 2026 were more alike than the whole before window on both the challenge (+0.022, 73 problems) and the course problems (+0.020, 111 problems), although against 2021 alone the 2026 changes are $-0.004$ and +0.008 (Figure~\ref{fig:timeline}a); the estimates use different reference periods. Both are worth following as AI use grows. A replication on platforms that record AI use per submission would connect the field and platform settings directly. The 13 PCK 2026 problems have been available on AOJ since November 2026 (problems 4096--4108)~\cite{watanobe2022online}, so once enough public solutions accumulate, the session's accepted solutions can be compared with solutions to the same problems, which removes the difference between problem sets in the field comparison.

\section{Limitations}\label{sec:limitations}

\paragraph{Observational design and field comparison.} No result is causal. The PCK 2026 comparison uses a pre-AI baseline of problems of the same contest origin rather than the same problems or a concurrent unassisted group, and the settings differ in participants, time limits, and environment (a four-hour AI-permitted session vs.\ practice submissions). The official contestants solved the same 13 problems on the same day and would form a concurrent group without AI, but their submissions cannot be used: the contestants did not consent to research use of their code, and the study's ethics approval and consent cover only the AI-permitted participants. Length adjustment, language restriction, and length-matched judge problems narrow these differences but do not remove them. The field study comprises 21 participants and 13 problems, and no information on their programming or contest experience was collected, so the two groups cannot be compared on experience.

\paragraph{Measure validity.} The measure targets the solution-level construct and discounts identifiers, layout, comments, and unused code by design, so convergence in naming or style lies outside its scope. The validation targets the author confound; a high AUC on this task does not show that the representation carries no author information. Within a problem, the measure separates different algorithms only moderately, so within-problem similarities reflect algorithmic agreement only in part, and its advantage over token TF-IDF there is small on DivAlgo. The algorithm labels come from language models (the DivAlgo labeller, and two LLM coders and an adjudicator that share one model), the blind human check covers 60 AOJ programs, an independent coder of another model gave the adjudicated label for 17 of the 52 programs on which the two coders disagreed, and the AOJ sample has few problems with both kinds of pairs. The stripped view relies on static reachability in the syntax tree and can remove declarations that act implicitly, for example through global initializers or macros, and it removed more code from the CodeNet than from the PCK 2026 solutions (mean share kept 0.935 against 0.999). Cut to the first 510-token window, the unadjusted field gap is smaller and its interval includes zero, and the comparison restricted to pairs of single-window programs rests on 6 PCK 2026 problems. Clusters formed with measure \#1 do not reproduce the number of labelled algorithms, so the study gives no count of distinct solutions per problem. The measure was trained on pre-AI C++ code, while the field data also include C and Java. Solutions shorter than 20 tokens and files without \texttt{main} were excluded. The calibration uses one contest template and, for the shared solution, only renamed identifiers and changed layout, so it does not cover partial reuse or a shared algorithm implemented independently.

\paragraph{Scope of the AOJ study.} The AOJ results concern public accepted C/C++ solutions to problems with enough solvers on both sides of the cut, and AOJ has no AI-use label, so the after side mixes assisted and unassisted solvers. About 62.5\% of accepted AOJ C/C++ solutions were public before the cut and 67.5\% after it, and private code was not collected. The solver population changed after the cut (Section~\ref{sec:data}); in the analyzed C/C++ samples, the median number of problems a solver had solved before fell from 88 to 55 on the challenge and from 40 to 36 on the course problems, so the C/C++ solvers after the cut are less experienced than those before it; the restriction to C/C++ and the adjustments for experience and returning solvers reduce but do not remove such composition effects. A median change close to zero does not exclude changes on subsets of problems, such as the JOI problems (+0.020). The bound on the converged share~\eqref{eq:dilution} assumes that converged solvers raise their similarity by the field gap on every problem and that their similarity to other solvers changes by zero or half the gap; the field gap itself comes from a comparison of different problems and settings. The model describes a large population; with $k$ converged solvers among the $n\leq25$ programs of a side, the share of converged pairs is $k(k-1)/(n(n-1))$, slightly below $q^2$, so the thresholds of the first case would be slightly higher. The thresholds are conditional bounds and do not estimate the share of solvers who used AI or changed their solutions. The after window ends in November 2026, so effects of later assistants are not covered.

\paragraph{Statistical analysis.} The AOJ analysis followed a plan written before any AOJ code was analyzed; the plan was pre-specified, not preregistered, and deviations are logged in it. The planned random-intercept mixed model was replaced by the pair-level model with problem fixed effects~\eqref{eq:fe}. On a pre-AI fake cut, this model gave $\beta=+0.008$ ($p=0.003$) where the primary test gave $-0.002$, which indicates anti-conservative standard errors or sensitivity to small mean shifts, so it is reported as a coefficient only (Supplementary Section~S5). The placement of PCK 2026 on the AOJ scale, the yearly comparison, and the subgroup results are descriptive. The planned split by time limit and the interaction tests of the subgroup analysis were not computed. The specification runs reuse the same data and indicate robustness to analytical choices, not independent replications. The primary AOJ intervals resample problems; resampling problems and solvers jointly widens them about twofold. The correlations of the validation AUC with the specification results treat the 15 measures as independent, although the measures share data and partly representations, so their $p$-values are nominal.

\paragraph{Mechanism and source.} The process contrasts are observational and compare the same participants at different points; they do not separate whether correctness itself, the prompting that leads to it, or the problems on which participants needed several attempts produce the higher similarity. The oracle scores cover only answers logged after a failed submission, so the correct/incorrect contrast rests on 103 and 113 participant--problem units on 11 problems, and edited submissions were too few for a separate contrast. For the median-based exact sign-flip test, the smallest attainable two-sided $p$-value is about 0.016 with 13 problems and 0.031 with 11, so after Holm correction over the five contrasts no contrast could fall below 0.05; the mean-based and sign tests were added as sensitivity analyses after the primary results were known. Correct model-only answers exist for 8 of the 13 problems, so the comparison on correct answers covers the easier problems; it rests on 7 and 8 problems, and its intervals reach +0.031 and +0.013, so it shows no detectable difference without establishing equivalence. The model-only answers come from single requests with the problem PDF and a fixed instruction, without the conversations of the session, from the three aliases that dominated 202 of the 216 units, and after the session, so provider-side changes to the models cannot be excluded. Provider and alias labels use each solver's dominant provider per problem, some solvers received no answer, and one provider supplied most answers, so the source intervals remain wide.

\paragraph{Similarity is not authorship.} Shared code does not show copying, misconduct, or who wrote the code, and it does not measure learning, skill, or creativity.

\section{Conclusion}\label{sec:conclusion}

This study examined whether programmers' solutions become more alike when AI assistance is used, with a similarity measure validated against author effects. In a session with logged AI assistance on contest problems, accepted solutions were markedly more alike than pre-AI solutions to problems of the same origin, also within languages, under the raw view, and against length-matched and same-origin judge problems, and similarity was descriptively higher at later and correct points of the process, from first to last AI answers and from rejected to accepted submissions; fresh answers from the session's models, sampled without participants, lie about four fifths as far above pre-AI solutions as the accepted C++ submissions, and on the problems that single requests solved, the accepted submissions are not detectably more alike than the correct model answers; same-provider pairs showed no detectable increase in similarity. On a public online judge, the median within-problem change in the similarity of public accepted C/C++ solutions from before to after the release of ChatGPT, through November 2026, was close to zero for both contest and course problems, and the upper confidence limit was about 6\% of the field gap (11\% when problems and solvers are resampled jointly). Under a conditional dilution model, this upper limit corresponds to convergence of the session's strength among 6.3\% to 25.0\% of the solvers (11.0\% to 33.2\% under the joint resampling). On the same data, measures that respond to the author or keep unused template code report convergence. Whether AI makes code more alike therefore depends on a measure that tracks the solution rather than the author and on data that observe AI use; with both, solutions are markedly more alike where AI use is pervasive and logged, and the median change among the public C/C++ solutions of the online judge is close to zero.

\section*{Data Availability}
The analysis code, pseudonymized code-free similarity tables sufficient to recompute the main results, the aggregate outputs, and the figures are available at \url{https://github.com/mdaniel-108/ai-solution-convergence}. The supplementary material documents the AOJ analysis plan and its deviations, the complete specification results, a test of the analysis pipeline on pre-AI data, the codebook of the algorithm labels, and the AOJ data. The fine-tuned model was initialized from the public UniXcoder base model~\cite{guo2022unixcoder} (Apache-2.0 license) and trained on Project CodeNet data only; its weights are available at \url{https://huggingface.co/mdaniel-108/unixcoder-solution-similarity} (Apache-2.0 license), and the released training code reproduces them. PCK 2026 participant code, prompts, assistant answers, timestamps, and identifiers are not released, and AOJ and CodeNet source code is not redistributed.

\bibliographystyle{ACM-Reference-Format}
\bibliography{refs}

\end{document}